\ifx\XeTeXversion\undefined\pdfoutput=1\fi % arXiv: pdflatex; local builds with tectonic (XeTeX) skip it
\documentclass[10pt,a4paper]{article}
\usepackage[T1]{fontenc}
\usepackage[utf8]{inputenc}
\usepackage{lmodern}
\usepackage[margin=2.2cm]{geometry}
\usepackage{amsmath,amssymb,amsthm}
\newtheorem{lemma}{Lemma}
\newtheorem{proposition}[lemma]{Proposition}
\usepackage{booktabs,multirow,longtable,array,tabularx}
\usepackage{graphicx}
\usepackage[table]{xcolor}
\usepackage{microtype}
\usepackage{caption}
\usepackage[hidelinks]{hyperref}
\usepackage{xspace}
\usepackage[section]{placeins}
\newcommand{\defnum}[2]{\expandafter\def\csname num@#1\endcsname{#2}}
\newcommand{\nm}[1]{\ifcsname num@#1\endcsname\csname num@#1\endcsname\else\textbf{\textcolor{red}{??#1??}}\fi}
\defnum{A-adj-gm}{2.33}
\defnum{A-adj-min}{1.34}
\defnum{A-adj-n}{21}
\defnum{A-adj-ours}{21}
\defnum{A-gm}{3.0}
\defnum{A-max}{6.4}
\defnum{A-min}{1.5}
\defnum{A-n}{34}
\defnum{A-oursbest}{34}
\defnum{A-records}{12,524}
\defnum{A-scanrows}{201}
\defnum{A400-bw-max}{7.3}
\defnum{A400-bw-min}{1.9}
\defnum{A400-hi-faiss_rabitq_ivf}{92}
\defnum{A400-hi-scann}{100}
\defnum{A400-lo-faiss_rabitq_ivf}{57}
\defnum{A400-lo-scann}{23}
\defnum{A400-min-faiss_bin_hnsw}{98.7}
\defnum{A400-min-graphflat}{98.4}
\defnum{A400-min-ours_scan}{99.7}
\defnum{A400-min-ours_walk}{99.3}
\defnum{A400-min-usearch_b1_rescore}{98.4}
\defnum{A400-ws-mid-arm-max}{1.4}
\defnum{A400-ws-mid-arm-min}{1.4}
\defnum{A400-ws-mid-max}{0.9}
\defnum{A400-ws-mid-min}{0.6}
\defnum{A400-ws-small-max}{1.6}
\defnum{A400-ws-small-min}{1.2}
\defnum{Aall-exc}{0}
\defnum{Aall-min-faiss_bin_hnsw}{94.6}
\defnum{Aall-min-hnswlib_f32}{97.9}
\defnum{Aall-min-ours_scan}{97.1}
\defnum{Aall-min-ours_walk}{95.2}
\defnum{Aall-min-scann}{11.3}
\defnum{Aall-n}{706}
\defnum{Aall-noours}{123}
\defnum{Aonly-1000}{6}
\defnum{Aonly-400}{21}
\defnum{Aonly-small}{96}
\defnum{Atot-1000}{189}
\defnum{Atot-400}{202}
\defnum{Atot-small}{315}
\defnum{B-distinct}{2,539}
\defnum{B-records}{3,340}
\defnum{R-amd}{10}
\defnum{R-arm}{6}
\defnum{R-box}{10}
\defnum{R-intel}{5}
\defnum{R-mac}{4}
\defnum{R-max}{10}
\defnum{R-min}{4}
\defnum{aa-hw-amd}{2.3}
\defnum{build-n-exceed}{eight}
\defnum{build-ours-h}{5.6}
\defnum{build-ours-peak}{15.7}
\defnum{build-ours-s}{20,303}
\defnum{build-peak-common}{6}
\defnum{build-rival-max-s}{6,844}
\defnum{build-threads}{16}
\defnum{byp-n}{40}
\defnum{byp-ours-max}{166}
\defnum{byp-ours-min}{75}
\defnum{byp-slower}{36}
\defnum{ca-cells}{21}
\defnum{ca-rot512-100}{10}
\defnum{ca-sign512-100}{9}
\defnum{ca-sign512-400}{16}
\defnum{ca-sign768-100}{16}
\defnum{ca-sign768-400}{20}
\defnum{cells-0995}{76}
\defnum{cold-ours-intel}{3.5}
\defnum{cold-rivalmax-intel}{23.8}
\defnum{cold-rivalmin-intel}{4.1}
\defnum{common-gm-098}{0.82}
\defnum{common-gm-099}{1.04}
\defnum{common-gm-0995}{1.13}
\defnum{common-n}{65}
\defnum{cpu-amd-model}{9R45}
\defnum{cpu-arm-core}{Neoverse V2}
\defnum{cpu-box-name}{AMD EPYC Milan}
\defnum{cpu-box-ncpu}{8}
\defnum{cpu-intel-model}{6975P-C}
\defnum{csn1m-bge-s1}{2000 or 3000}
\defnum{delta}{0.005}
\defnum{delta-pct-max}{4.0}
\defnum{delta-pct-min}{0.6}
\defnum{f16-n}{3}
\defnum{f16-qmax}{0.0002}
\defnum{f16-tmax}{1.03}
\defnum{f16-tmax-pct}{2.8}
\defnum{f16-tmin}{1.00}
\defnum{f32-gb-1m}{3.09}
\defnum{faster-all}{32}
\defnum{faster-large}{13}
\defnum{faster-mid}{9}
\defnum{faster-small}{10}
\defnum{fiqa-bge-amd}{0.69}
\defnum{fiqa-bge-arm}{1.41}
\defnum{fiqa-bge-intel}{0.88}
\defnum{floor-adj-amd}{1.77}
\defnum{floor-adj-arm}{1.80}
\defnum{floor-adj-intel}{1.45}
\defnum{floor-gain-amd-r}{1.2}
\defnum{floor-gain-max}{1.21}
\defnum{floor-gain-min}{1.18}
\defnum{floor-n-lower}{two}
\defnum{floor-nq-effort}{30}
\defnum{floor-q-effort}{40}
\defnum{freeze-files}{1,518}
\defnum{freeze-match}{1,517}
\defnum{gm-all-099}{1.07}
\defnum{gm-all-0995}{1.13}
\defnum{gm-amd-099}{1.11}
\defnum{gm-arm-099}{1.06}
\defnum{gm-box-099}{0.94}
\defnum{gm-intel-099}{0.98}
\defnum{gm-large}{1.97}
\defnum{gm-mac-099}{1.44}
\defnum{gm-mid}{0.96}
\defnum{gm-small}{0.77}
\defnum{gmn-all-099}{73}
\defnum{hojobs}{103,392}
\defnum{inst-amd}{c8a.4xlarge}
\defnum{inst-arm}{c8g.4xlarge}
\defnum{inst-intel}{c8i.4xlarge}
\defnum{kt-anon-mb}{487}
\defnum{kt-scan-after}{279}
\defnum{kt-scan-before}{287}
\defnum{kt-walk-after}{242}
\defnum{kt-walk-before}{270}
\defnum{kv-max}{143}
\defnum{kv-min}{10}
\defnum{laptop-default}{85}
\defnum{laptop-exact}{326}
\defnum{laptop-flat}{25}
\defnum{laptop-ours}{46}
\defnum{laptop-s}{23}
\defnum{mac-mem-gb}{128}
\defnum{max-all}{5.19}
\defnum{max-large}{5.19}
\defnum{max-mid}{2.53}
\defnum{max-small}{2.21}
\defnum{mech-fb}{4.00}
\defnum{mech-fb-max}{4.31}
\defnum{mech-fb-min}{3.17}
\defnum{mech-fh}{3.27}
\defnum{mech-fh-max}{3.81}
\defnum{mech-fh-min}{2.65}
\defnum{mech-flat-co}{1.47}
\defnum{mech-flat-co-max}{1.55}
\defnum{mech-flat-co-min}{1.31}
\defnum{mech-flat-hc}{1.77}
\defnum{mech-flat-hc-max}{2.64}
\defnum{mech-flat-hc-min}{1.18}
\defnum{mech-hb-adapt}{1.36}
\defnum{mech-hb-adapt-max}{1.55}
\defnum{mech-hb-adapt-min}{1.17}
\defnum{mech-hb-fixed}{1.23}
\defnum{mech-hb-fixed-max}{1.31}
\defnum{mech-hb-fixed-min}{1.10}
\defnum{mech-n}{7}
\defnum{mech-share}{15}
\defnum{mem-index-ours}{2.6}
\defnum{mem-nriv-intel}{16}
\defnum{mem-ours-amd}{3.8}
\defnum{mem-ours-arm}{3.8}
\defnum{mem-ours-intel}{3.8}
\defnum{mem-refine-max-intel}{3.6}
\defnum{mem-refine-min-intel}{3.0}
\defnum{mem-rivalmax-intel}{4.1}
\defnum{mem-rivalmin-intel}{1.1}
\defnum{mem-smaller-intel}{15}
\defnum{mem-unattr-ours}{1.3}
\defnum{min-all}{0.34}
\defnum{min-large}{0.59}
\defnum{min-mid}{0.34}
\defnum{min-small}{0.37}
\defnum{n-large}{21}
\defnum{n-mid}{19}
\defnum{n-small}{33}
\defnum{nconfirm}{13}
\defnum{ndescr}{2}
\defnum{nprimary}{15}
\defnum{nprimaryfaster}{6}
\defnum{nprimarypass}{12}
\defnum{nprimaryslower}{6}
\defnum{ours-below-floor}{52}
\defnum{ours-miss-0995}{13}
\defnum{ours-nopoint-099}{3}
\defnum{ours-nopoint-0995}{11}
\defnum{perf-br-x-arm}{18}
\defnum{perf-br-x-intel}{10}
\defnum{perf-cyc-x-amd}{4.2}
\defnum{perf-cyc-x-intel}{2.0}
\defnum{perf-ins-x-amd}{3.3}
\defnum{perf-ins-x-intel}{2.4}
\defnum{perf-ipd-faiss-max}{198}
\defnum{perf-ipd-faiss-min}{192}
\defnum{perf-ipd-ours-max}{75}
\defnum{perf-ipd-ours-min}{53}
\defnum{perf-ndis-faiss}{25,127}
\defnum{perf-ndis-ours}{27,664}
\defnum{perf-rec-dis-max}{52}
\defnum{perf-rec-dis-min}{35}
\defnum{perf-rec-heap-max}{17}
\defnum{perf-rec-heap-min}{16}
\defnum{perf-rec-loop-max}{23}
\defnum{perf-rec-loop-min}{17}
\defnum{pl-blocks}{72}
\defnum{pl-dropped-w}{no}
\defnum{pl-f16-gb}{1.5}
\defnum{pl-gm}{2.17}
\defnum{pl-int8-gb}{0.5}
\defnum{pl-max}{2.75}
\defnum{pl-min}{1.41}
\defnum{pl-n-w}{six}
\defnum{pl-qpass-w}{three}
\defnum{pl-reruns-w}{no}
\defnum{pl-slow}{5.4}
\defnum{pl-total-gb}{2}
\defnum{post-eq-n}{168}
\defnum{post-eqb-gm}{2.7}
\defnum{post-eqb-max}{4.7}
\defnum{post-eqb-min}{1.6}
\defnum{post-eqb-n}{84}
\defnum{post-eqf-gm}{9.2}
\defnum{post-eqf-max}{28.9}
\defnum{post-eqf-min}{4.8}
\defnum{post-eqf-n}{84}
\defnum{post-fast-faults-med}{0}
\defnum{post-fs-max}{4.9}
\defnum{post-fs-min}{2.8}
\defnum{post-rounds-ours}{852}
\defnum{post-rounds-riv}{2516}
\defnum{post-shared-ours-intel}{79}
\defnum{post-shared-riv-intel}{206}
\defnum{post-shared-x-amd}{3.1}
\defnum{post-shared-x-arm}{1.6}
\defnum{post-shared-x-intel}{2.6}
\defnum{post-shared-x-max}{3.1}
\defnum{post-shared-x-min}{1.6}
\defnum{post-slow-faults-med}{72,136}
\defnum{post-slow-faults-min}{12,306}
\defnum{post-slow-ours}{43}
\defnum{post-slow-riv}{0}
\defnum{post-slowA-int8}{4}
\defnum{post-slowA-n}{16}
\defnum{post-slowA-rescore}{12}
\defnum{postb-default-qmin}{0.9712}
\defnum{postb-default-tmax}{2.6}
\defnum{postb-default-tmin}{0.2}
\defnum{postb-gm}{1.72}
\defnum{postb-n}{15}
\defnum{postb-native-max}{94}
\defnum{postb-native-med}{67}
\defnum{postb-native-min}{55}
\defnum{postb-wins}{13}
\defnum{powermax}{1.00}
\defnum{powermin-a}{0.59}
\defnum{powermin-s}{0.62}
\defnum{prim-fail-diff}{-0.0015}
\defnum{prim-fail-nq}{259}
\defnum{qexact-max}{0.891}
\defnum{qexact-min}{0.125}
\defnum{rec-dist-low}{9}
\defnum{rec-dist-low-meet}{9}
\defnum{rec-dist-min}{0.78}
\defnum{rec-dist-n}{22}
\defnum{rec-ours-med}{0.92}
\defnum{rec-ours-min}{0.78}
\defnum{rec-riv-med}{0.93}
\defnum{rec-riv-min}{0.81}
\defnum{recdoc-low}{9}
\defnum{recdoc-min}{0.78}
\defnum{recdoc-n}{22}
\defnum{recfig-main-himiss}{6}
\defnum{recfig-main-lowkeep}{14}
\defnum{recfig-main-n}{58}
\defnum{recfig-rep-n}{480}
\defnum{recfig-rep-out}{64}
\defnum{rep-cqa-diff-max}{0.0000}
\defnum{rep-cqa-diff-min}{-0.0010}
\defnum{rep-cqa-margin}{-0.0021}
\defnum{rep-cqa-ndev}{7,887}
\defnum{rep-cqa-nho}{5,258}
\defnum{rep-cqa-nq}{13,145}
\defnum{rep-dropped-w}{one}
\defnum{rep-gm}{2.25}
\defnum{rep-joint-w}{three}
\defnum{rep-max}{2.83}
\defnum{rep-min}{1.45}
\defnum{rep-msm-ndev}{4,188}
\defnum{rep-msm-nho}{2,792}
\defnum{rep-msm-nq}{6,980}
\defnum{rep-n-w}{six}
\defnum{rep-native}{80}
\defnum{rep-native-reruns}{four}
\defnum{rep-p99}{1.65}
\defnum{rep-q-p-amd-cqadup}{0.021}
\defnum{rep-ratio-amd-cqadup}{2.13}
\defnum{rep-ratio-arm-cqadup}{2.15}
\defnum{rep-reruns-pass-w}{three}
\defnum{rep-reruns-w}{four}
\defnum{rep-sens-cell}{AMD, MS MARCO}
\defnum{rep-sens-f1}{25,355}
\defnum{rep-sens-f2}{50,264}
\defnum{rep-sens-p}{0.051}
\defnum{rep-sens-ratio}{2.00}
\defnum{rep-share-ours-cqa}{0.9910}
\defnum{rep-share-ours-cqa-lo}{0.9867}
\defnum{rep-share-ours-msm}{0.9981}
\defnum{rep-share-ours-msm-lo}{0.9958}
\defnum{repairjobs}{2,493}
\defnum{repairshare}{2.4\%}
\defnum{reprec-cqa-excl95}{31}
\defnum{reprec-cqa-fail}{32}
\defnum{reprec-cqa-meet}{157}
\defnum{reprec-cqa-min}{0.90}
\defnum{reprec-cqa-n}{240}
\defnum{reprec-msm-excl95}{26}
\defnum{reprec-msm-fail}{60}
\defnum{reprec-msm-meet}{133}
\defnum{reprec-msm-min}{0.92}
\defnum{reprec-msm-n}{240}
\defnum{rescore-ours-intel}{0.49}
\defnum{rescore-riv-intel}{1.03}
\defnum{rescore-x-amd}{4.1}
\defnum{rescore-x-arm}{2.1}
\defnum{rescore-x-intel}{2.1}
\defnum{ret-ours-bound}{33}
\defnum{ret-ours-boundpct}{45}
\defnum{ret-ours-n}{73}
\defnum{ret-riv-bound}{588}
\defnum{ret-riv-boundpct}{60}
\defnum{ret-riv-n}{973}
\defnum{ret-riv-point}{865}
\defnum{ret-riv-pointpct}{89}
\defnum{rounds-ours}{14,902}
\defnum{rounds-riv}{95,040}
\defnum{scann-ovh-amd}{1.7}
\defnum{scann-ovh-arm}{2.7}
\defnum{scann-ovh-intel}{1.8}
\defnum{screen-med}{1.7}
\defnum{screen-n}{126}
\defnum{screen-p10}{1.3}
\defnum{screen-p90}{1.9}
\defnum{screen-qmax}{+0.0001}
\defnum{screen-qmin}{-0.0001}
\defnum{sens-meanlog-all}{0.96}
\defnum{sens-meanlog-large}{1.33}
\defnum{sens-meanlog-large-n}{21}
\defnum{sens-meanlog-large-wins}{14}
\defnum{sens-meanlog-mid}{0.96}
\defnum{sens-meanlog-small}{0.77}
\defnum{sens-median-large}{1.97}
\defnum{sens-median-mid}{0.96}
\defnum{sens-median-small}{0.77}
\defnum{set-advtest-dev}{1,800}
\defnum{set-advtest-doc}{19,210}
\defnum{set-advtest-ho}{1,200}
\defnum{set-advtest-vec}{21,731}
\defnum{set-cqadup-dev}{7,887}
\defnum{set-cqadup-doc}{457,199}
\defnum{set-cqadup-forums}{12}
\defnum{set-cqadup-ho}{5,258}
\defnum{set-cqadup-vec}{457,199}
\defnum{set-csn1m-dev}{3,600}
\defnum{set-csn1m-doc}{1,003,821}
\defnum{set-csn1m-ho}{2,400}
\defnum{set-csn1m-vec}{1,004,739}
\defnum{set-d20k-dev}{3,600}
\defnum{set-d20k-doc}{19,082}
\defnum{set-d20k-ho}{2,400}
\defnum{set-d20k-vec}{20,000}
\defnum{set-dall-dev}{3,600}
\defnum{set-dall-doc}{139,531}
\defnum{set-dall-ho}{2,400}
\defnum{set-dall-vec}{140,449}
\defnum{set-fiqa-dev}{389}
\defnum{set-fiqa-doc}{57,638}
\defnum{set-fiqa-ho}{259}
\defnum{set-fiqa-vec}{57,638}
\defnum{set-gcsn-dev}{3,600}
\defnum{set-gcsn-doc}{6,000}
\defnum{set-gcsn-ho}{2,400}
\defnum{set-gcsn-vec}{6,918}
\defnum{set-msm-judged}{7,433}
\defnum{set-msm-others}{8,834,390}
\defnum{set-msmarco1m-dev}{4,188}
\defnum{set-msmarco1m-doc}{1,000,000}
\defnum{set-msmarco1m-ho}{2,792}
\defnum{set-msmarco1m-vec}{1,000,000}
\defnum{set-quora-dev}{6,000}
\defnum{set-quora-doc}{522,931}
\defnum{set-quora-ho}{4,000}
\defnum{set-quora-vec}{522,931}
\defnum{short-ours-B}{2.0}
\defnum{short-riv-A}{0.012}
\defnum{size-ours-gb}{2.77}
\defnum{slow-moved}{29}
\defnum{slow-ours}{404}
\defnum{slow-ours-pct}{2.7}
\defnum{slower-all}{34}
\defnum{slower-large}{2}
\defnum{slower-mid}{9}
\defnum{slower-small}{23}
\defnum{sm-n}{814}
\defnum{sm-top10}{0}
\defnum{st-next-max}{5.0}
\defnum{st-next-min}{3.0}
\defnum{st-shared-max}{1.38}
\defnum{st-shared-min}{0.74}
\defnum{tail-n}{73}
\defnum{tail-p50}{1.07}
\defnum{tail-p99}{0.55}
\defnum{ties-cross}{97.8}
\defnum{ties-mrr}{0.0001}
\defnum{ties-orders}{5}
\defnum{ties-set}{28}
\defnum{ties-top10}{1.6}
\defnum{tune-max}{84}
\defnum{tune-ours}{11}
\defnum{typ-all}{FAISS binary flat (29 of 73)}
\defnum{typ-large}{FAISS binary HNSW (8 of 21)}
\defnum{typ-mid}{FAISS IVF-PQ fast scan (7 of 19)}
\defnum{typ-small}{FAISS binary flat (23 of 33)}
\defnum{ver-faiss}{v1.15.1}
\defnum{ver-scann}{1.4.2}
\defnum{ver-scann-py-arm}{3.9}
\defnum{ver-svs}{v0.4.0}
\defnum{ver-usearch}{v2.26.4}
\defnum{wins-all-099}{38}



\newcommand{\rr}[3]{\begin{tabular}[t]{@{}r@{}}#1\\[-3pt]{\tiny[#2,\,#3]}\end{tabular}}
\newcommand{\loss}[1]{\textbf{\textcolor{red!65!black}{#1}}}
\newcommand{\rb}[2]{\begin{tabular}[t]{@{}r@{}}#1\\[-3pt]{\tiny$\ge$\,#2}\end{tabular}}
\newcommand{\sweet}{sweet-ANN\xspace}
\newcommand{\fr}{f}
\newcommand{\us}{\ensuremath{\mu}s}
\newcommand{\X}{\ensuremath{\times}\xspace} % a ratio: 1.45--2.83\X
\newcommand{\headlinetable}[2]{%
\begin{table}[t]\centering\scriptsize
\caption{\textbf{Ratios vary more between sets than between CPUs.} Main-study pipeline comparison at $\fr = #1$,
held-out, exploratory: latency of the dev-fastest library divided by ours (frozen points), median over rounds, with
the 95\% bootstrap interval over rounds. Above 1: ours is faster. \loss{Red}: the whole interval is below 1.
$^\dagger$: our point misses $\fr$ on held-out (point estimate); $^\ddagger$: the library's point misses it.
$^\ast$: the interval spans more than a factor of 10 and carries no information. Geometric means: all cells, and cells
where both points meet $\fr$ (counts in brackets).}\label{tab:headline#2}
\setlength{\tabcolsep}{2pt}
\begin{tabular}{ll*{5}{r}}\toprule
Set & Model & Intel & AMD & Graviton4 & EPYC Milan VM & M3 Max \\\midrule
\input{tables/headline-#2.tex} 
\bottomrule\end{tabular}
\end{table}}
\newcommand{\compAtable}[2]{%
\begin{table}[t]\centering\scriptsize
\caption{\textbf{Generators under one rescoring procedure on #2.} Held-out generator comparison: every generator feeds
the same int8 screen and full-vector rescoring at $C = 400$, $H = 100$, at its smaller declared effort ($ef = C$ for
graphs). Cells: \us{} per query and, in brackets, retained share of exact quality. One model per set kind
(CodeRankEmbed for code, bge-base-en-v1.5 for BEIR). Empty: the generator does not run on this machine or was not
planned there.}\label{tab:compA-#1}
\setlength{\tabcolsep}{0.7pt}
\begin{tabular}{l*{11}{r}}\toprule
Set & \rotatebox{70}{our scan} & \rotatebox{70}{our walk} & \rotatebox{70}{FAISS binary flat} & \rotatebox{70}{FAISS binary HNSW} & \rotatebox{70}{USearch binary HNSW} & \rotatebox{70}{hnswlib} & \rotatebox{70}{FAISS HNSW float32} & \rotatebox{70}{FAISS RaBitQ flat} & \rotatebox{70}{FAISS RaBitQ-IVF} & \rotatebox{70}{ScaNN} & \rotatebox{70}{DiskANN Vamana} \\\midrule
\input{tables/compA-#1.tex} 
\bottomrule\end{tabular}
\end{table}}
\newcommand{\memtable}[2]{%
\begin{table}[t]\centering\scriptsize
\caption{\textbf{Memory and cold start, #2.} $\fr = 0.99$, pipeline comparison: held-out latency, retained share,
resident memory after the timed pass, and cold start (index load plus the first query after the page cache is
dropped).}\label{tab:mem-#1}
\begin{tabular}{llrrrr}\toprule
CPU & System & \us{} & Retained & RSS MB & Cold ms\\\midrule
\input{tables/mem-#1.tex} 
\bottomrule\end{tabular}
\end{table}}
\title{Evaluating Vector Search at Fixed Retrieval Quality:\\A Cross-Architecture CPU Benchmark of ANN Libraries}
\author{Marko Sladojevi\'{c}\textsuperscript{1} and Marko Arsenovi\'{c}\textsuperscript{1,*}\\[4pt]
  \small\textsuperscript{1}Faculty of Technical Sciences, University of Novi Sad, 21000 Novi Sad, Serbia\\
  \small\textsuperscript{*}Correspondence: \texttt{arsenovic@uns.ac.rs}}
\date{}

\begin{document}
\maketitle

\begin{abstract}
Approximate nearest-neighbour indexes are usually compared at a recall target, although applications see the retrieval
quality of the final ranking; on code search, recall misjudged that quality in both directions (exploratory). We
therefore hold each system to its fastest configuration that keeps 99\% of exact-search MRR@10 or nDCG@10 on
development queries by a bootstrap lower bound, frozen before any held-out query runs; this selects configurations and
guarantees nothing for new queries. Our system, \sweet from the open-source sweet-search engine, finds candidates with
binary codes (an exact scan up to 150k vectors, an HNSW walk above) and rescores them. It is compared with six
libraries (FAISS, USearch, hnswlib, ScaNN, DiskANN and Intel SVS) on five x86 and ARM CPUs, one query at a time on one
core. In a pre-registered replication on two fresh sets of 0.5M and 1M vectors, with one embedding model and three cloud
CPUs, it was faster than the dev-fastest library in all \nm{rep-n-w} latency tests under the declared page-fault rule
(\nm{rep-min}--\nm{rep-max}\X), also with the index preloaded (post hoc). Faster and non-inferior together held in
\nm{rep-joint-w} of \nm{rep-n-w} tests, all on MS MARCO; on CQADupStack neither our system nor the selected libraries
kept 99\% by the held-out bound. The harness, frozen configurations and records are released.
\end{abstract}

\section{Introduction}\label{sec:intro}

Dense retrieval for code search and question answering often runs on one CPU core, next to the application, over a
corpus of thousands to about a million vectors. At this size every design is practical: an exact scan, a quantised
flat scan, a graph or a partition index. Benchmarks such as ANN-Benchmarks~\cite{aumuller2020annbenchmarks} made the
comparison of these designs routine and repeatable, and they rank them by recall against the exact neighbours. A
deployed system, however, rescores the candidates and maps vectors to documents, and its users see the retrieval quality of
the final ranking: how high the relevant documents rank, by MRR@10 or nDCG@10. Recent work argues that
neighbour recall can mislead about that quality~\cite{chen2026iceberg,dimitropoulos2026recall,kuffo2026semantic}.

\begin{figure}[t]\centering
\includegraphics[width=\textwidth]{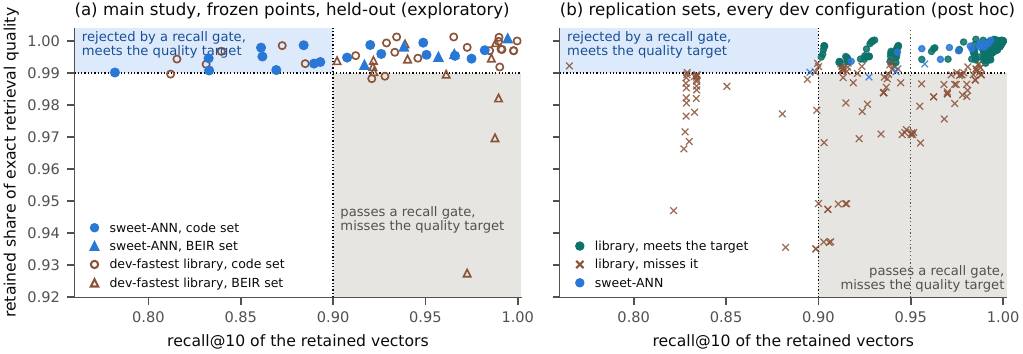}
\caption{\textbf{Recall misjudges retrieval quality in both directions.} Recall@10 of the retained vectors against the
retained share of exact retrieval quality, with a recall gate at 0.9 and the quality target at 0.99. Shaded: the gate rejects
configurations that meet the target (top left) or passes configurations that miss it (bottom right). (a) Main study,
held-out, exploratory: the \nm{recfig-main-n} distinct frozen points at $\fr = 0.99$; filled ours, open the
dev-fastest libraries; circles code sets, triangles BEIR sets. (b) Replication sets, dev queries, post hoc: all
\nm{recfig-rep-n} configurations, marked by meeting the target by the bound; \nm{recfig-rep-out} lie outside the axes,
all missing it. The lighter dotted line in (b) is a gate at 0.95.}\label{fig:recall}
\end{figure}

We find that a recall target misjudges retrieval quality in both directions (Figure~\ref{fig:recall}), and we show
that at $k = 10$ every recall gate between 0.1 and 0.9 can reject a configuration that meets a quality target and accept
one that misses it (Proposition~\ref{prop:recall}). On our code-search
sets, \nm{rec-dist-low} of \nm{rec-dist-n} distinct operating points of our cascade have recall@10 between
\nm{rec-dist-min} and 0.9, yet keep 99\% of the retrieval quality of exact search (exploratory). A recall gate at 0.9 would
reject all of them. On two fresh sets the gap is smaller, but a gate at 0.9 still admits \nm{reprec-cqa-fail} and
\nm{reprec-msm-fail} configurations that miss the quality target, and a gate at 0.95 rejects \nm{reprec-cqa-excl95} and
\nm{reprec-msm-excl95} configurations that meet it.

We ask: \emph{at a fixed fraction of the retrieval quality of exact search, which index answers a single query fastest on a
CPU, and how does the answer change with corpus size and CPU?} The system under test is \sweet, the binary cascade of the open-source code-search engine
sweet-search~\cite{sweetsearch_repo}: a 512-bit sign code of each vector, an exact scan of the codes up to 150,000 vectors and an HNSW
graph on them above that, an int8 screen and float16 rescoring. The method is not new (Section~\ref{sec:related}). The
question is how fast a careful implementation of it is against the main CPU libraries when all of them are held to the
same retrieval quality. The tool is ours, so we treat the study as a test of our own design and fix its rules in advance.

ANN-Benchmarks and Big-ANN~\cite{simhadri2024bigann23} select operating points at a recall target and do not
pre-register them. Iceberg~\cite{chen2026iceberg} follows the loss through the whole pipeline, and Lin~\cite{lin2025operational}
measures retrieval quality inside Lucene. VecDBLens~\cite{zhou2026vecdblens} reports throughput among configurations that
keep at least 99\% of exact-search quality measured with relevance labels, so a quality-retention ratio is not new in
itself. None of these studies selects the operating point on dev queries with a confidence bound, freezes it, and
tests the comparison on fresh data.

Each system in our protocol runs at the fastest configuration of its declared grid that keeps a fraction $\fr = 0.99$
of exact-search MRR@10 or nDCG@10. The configuration is chosen on dev queries with a cluster-bootstrap bound and frozen
with file hashes before any held-out query runs (Section~\ref{sec:protocol}). An exploratory main study on seven sets of
7k to 1M vectors suggested that the cascade is faster on the large ones. We tested that pattern in a pre-registered
replication on two fresh sets of 0.5M and 1M vectors. There the cascade was faster than the dev-fastest library in all
\nm{rep-n-w} tests, with one embedding model on three cloud CPUs (\nm{rep-min}--\nm{rep-max}\X, Section~\ref{sec:replication}). It was faster
again in all \nm{rep-n-w} with the index preloaded into memory, a post hoc rerun that removes the page-fault rule that
one pre-registered pass needed. Quality non-inferiority to that library was established on MS MARCO and not on CQADupStack, where neither our point
nor the selected libraries kept 99\% by the held-out bound; faster and non-inferior together held in \nm{rep-joint-w}
of \nm{rep-n-w} tests. In a
separate, post hoc analysis on 7k to 1M vectors, with the same codes and graph-construction parameters, FAISS and USearch binary HNSW
took \nm{post-eqb-min}--\nm{post-eqb-max}\X as long as our binary walk, which on MS MARCO computes slightly more distances
than FAISS (Section~\ref{sec:mechanism}). The advantage depends on corpus size: in the exploratory main study the cascade was faster on
the large sets and slower than an exact binary scan in FAISS on the small code sets of 7k to 22k vectors
(Section~\ref{sec:losses}).

\paragraph{Contributions.}
\begin{itemize}\setlength{\itemsep}{1pt}
\item A protocol and harness that compare vector indexes at a fixed share of exact retrieval quality, selected on dev queries with a confidence bound, frozen, and tested on fresh data (Sections~\ref{sec:protocol} and~\ref{sec:availability}).
\item Evidence that a recall target misjudges retrieval quality in both directions (Section~\ref{sec:recall}).
\item A confirmatory speed result on 0.5M to 1M vectors (Section~\ref{sec:replication}) and, separately, an equal-settings comparison of binary HNSW walks (Section~\ref{sec:mechanism}).
\end{itemize}
The replication is confirmatory, the main study is exploratory, and the mechanism checks are post hoc. The code-set
results are exploratory also because our production defaults were tuned earlier on the same code queries. Our stance
is that vector indexes should be compared at a fixed share of exact retrieval quality, chosen on dev data and tested on
fresh data, not at a recall target. Implementations should be compared at equal distance counts before a speed
difference is credited to the algorithm.

\section{Related work}\label{sec:related}

\paragraph{ANN benchmarks.} ANN-Benchmarks~\cite{aumuller2020annbenchmarks} and the Big-ANN
competitions~\cite{simhadri2022bigann21,simhadri2024bigann23} compare libraries by recall against exact neighbours and
by throughput, at up to a billion vectors. Experimental studies of graph indexes~\cite{wang2021graphsurvey,azizi2025graphvector}
compare many graph methods with the same recall metric. Bang for the Buck~\cite{kuffo2025bang} compares vector search on
cloud CPUs for cost and speed at fixed recall.

\paragraph{Alternatives to neighbour recall.} Iceberg~\cite{chen2026iceberg} argues that recall against exact neighbours can
mislead and follows the loss through the whole pipeline, from the embedding onward. Recall What Matters~\cite{dimitropoulos2026recall} argues
that Recall@$k$ forces more computation than the application needs and proposes a distance-based alternative without relevance
labels. Semantic recall~\cite{kuffo2026semantic} counts only the exact neighbours that are relevant to the query, so a
list is not charged for missing neighbours that are not relevant; tolerant recall approximates it without relevance
labels, and tuning indexes for either measure improved the cost--quality trade-off. We keep standard recall as a
diagnostic and fix a share of the quality of the final ranking instead. Lin~\cite{lin2025operational} compares HNSW and flat indexes, with and without quantisation, inside Lucene on
BEIR, and reports indexing time, query speed and quality; earlier work argued that one general engine is enough for
dense retrieval~\cite{xian2024lucene}. VecDBLens~\cite{zhou2026vecdblens} divides the recall of an ANN configuration,
measured against relevance labels, by that of flat exact search under the same embedding, and compares the throughput of
configurations that keep at least 99\% of it, across embedding models, indexes and query settings on CPU and GPU. It
therefore already fixes a share of exact-search quality. It does not select configurations on development queries with
a confidence bound, freeze them, or test the comparison on fresh data, and it does not compare single-query CPU latency
across libraries. Table~\ref{tab:closest} sets our design next to these studies.

\begin{table}[t]\centering\footnotesize
\caption{\textbf{Only VecDBLens also fixes a share of exact quality; none selects on dev queries and tests on fresh data.} What each study targets and compares. ``Relevance'': quality measured with relevance labels on the final document ranking.}\label{tab:closest}
\begin{tabularx}{\textwidth}{>{\raggedright\arraybackslash}p{3.1cm}>{\raggedright\arraybackslash}p{2.6cm}X}\toprule
Study & Quality target & Systems and setting\\\midrule
ANN-Benchmarks, Big-ANN~\cite{aumuller2020annbenchmarks,simhadri2024bigann23} & recall & many libraries, throughput, up to $10^9$ vectors\\
Bang for the Buck~\cite{kuffo2025bang} & recall & libraries on cloud CPUs, cost and speed\\
Semantic Recall~\cite{kuffo2026semantic} & recall of relevant neighbours & indexes tuned for semantic or tolerant recall\\
Iceberg~\cite{chen2026iceberg} & application quality & end-to-end evaluation of vector search, from the embedding onward\\
Lin~\cite{lin2025operational} & relevance & HNSW and flat indexes inside Lucene, BEIR\\
VecDBLens~\cite{zhou2026vecdblens} & relevance, ${\ge}\,0.99$ of exact & embeddings, indexes and query settings, CPU and GPU throughput; no dev selection or fresh-data test\\
This paper & relevance, fixed fraction of exact & 16 index families from six libraries, behind one rescoring procedure and as library pipelines; single-query latency on five CPUs; dev-only selection, hashed freeze, pre-registered replication\\\bottomrule
\end{tabularx}
\end{table}

\paragraph{Indexes and quantisation.} HNSW~\cite{malkov2020hnsw} is the base graph of our cascade and of FAISS HNSW,
hnswlib and USearch. FAISS~\cite{johnson2021faissgpu,douze2024faiss} provides binary, scalar-quantised,
product-quantised~\cite{jegou2011pq} and RaBitQ~\cite{gao2024rabitq,gao2025extrabitq} indexes. ScaNN~\cite{guo2020scann}
uses anisotropic quantisation; SOAR~\cite{sun2023soar} adds spilled assignments. DiskANN~\cite{subramanya2019diskann}
builds the Vamana graph; SVS adds LVQ and LeanVec compression to it~\cite{aguerrebere2023lvq,tepper2024leanvec}.
Search-time methods such as CRouting~\cite{li2025crouting}, Ada-ef~\cite{zhang2026adaef}, DARTH~\cite{chatzakis2025darth}
and VSAG~\cite{zhong2025vsag} improve the recall--speed curve of graph search; none of them targets a retrieval-quality
fraction, and we do not test them.

\paragraph{Binary codes with rescoring.} Binary codes followed by a full-vector rerank appear in BPR~\cite{yamada2021bpr},
which learns the hash. The binary-then-int8 rescoring recipe was described for general embedding models
in~\cite{shakir2024embeddingquant}, and binary quantisation with rescoring is standard in engines: Lucene and
Elasticsearch BBQ~\cite{trent2024bbq}, Qdrant~\cite{qdrant2026quantization} and Weaviate~\cite{weaviate2026bq}. Our
cascade follows this recipe and adds no new method. Our codes use the sign of the first 512 of 768 dimensions. That
truncation suits models trained for nested dimensions, as in Matryoshka representations~\cite{kusupati2022matryoshka}.
The model cards and papers of our three models~\cite{suresh2025cornstack,gunther2023jina2,xiao2024cpack} describe
contrastive training and do not report nested-dimension training. The truncation is therefore a design choice of the
product, which this study does not justify. A post hoc check compares it with 768-bit codes and with a random rotation before the sign
(Section~\ref{sec:shared}).

\paragraph{Why engines are not compared.} Search engines that ship binary quantisation with rescoring add a server
process, a storage layer, inter-process communication and their own threading. They would add network or
inter-process round trips on top of the search, so we compare libraries called in process. Section~\ref{sec:limits}
discusses Lucene BBQ, the closest production relative of our cascade.

\paragraph{Methodology.} We follow the advice on reporting performance experiments~\cite{hoefler2015scientific} and on
measurement bias~\cite{mytkowicz2009wrongdata}, and the cloud-measurement guidance of~\cite{leitner2016patterns,uta2020bigdata}:
repeated rounds on several instances, A/A runs to size the number of rounds, and intervals for every ratio.

\section{Fixed-quality protocol and systems}\label{sec:protocol}

The protocol compares every system at its fastest configuration that keeps a fixed share of the retrieval quality of exact
search. That configuration is chosen on dev queries and frozen before any held-out query runs.

\subsection{The protocol}\label{sec:rules}

\paragraph{Retained retrieval quality.} For a query $q$, let $Q_{\text{sys},q}$ be MRR@10 (code sets) or nDCG@10 (BEIR
sets) of a system's final document ranking, and $Q_{\text{exact},q}$ the same measure for exact float32 search over the
same vectors. For a fraction $\fr$, let
\[
d_q = Q_{\text{sys},q} - \fr\, Q_{\text{exact},q},
\]
and let $\bar d$ be the mean of $d_q$ over the queries. A configuration \emph{meets} $\fr$ when $L(\bar d) \ge 0$, where
$L$ is the one-sided 97.5\% lower bound of $\bar d$ from a cluster bootstrap with 10,000 resamples. The main fraction is
$\fr = 0.99$; the main study also reports 0.98 and 0.995 (Appendix~\ref{app:fractions}).

\paragraph{Selection and freeze.} Queries are split once into dev (60\%) and held-out (40\%), seed 42. On dev queries
only, the operating point of a system $s$ with declared grid $\Theta_s$ is its fastest configuration that meets $\fr$:
\[
\theta_s^{*}(\fr) = \operatorname*{arg\,min}_{\theta \in \Theta_s} T_s(\theta)
\quad\text{ subject to }\quad L\bigl(\bar d(\theta)\bigr) \ge 0,
\]
where $T_s(\theta)$ is the median query time of one timed dev round and $\bar d(\theta)$ is computed on dev queries. The
points are frozen, with the SHA-256 of every harness file, plan and point file, before any held-out query runs.
Held-out results report each frozen point once and test again whether it meets $\fr$, by the point estimate and by the
bound. Appendix~\ref{app:freeze} gives the freeze and its repair history, and Appendix~\ref{app:deviations} every
departure from the plan.

\paragraph{Timing.} One process runs one system, build and round. It loads a serialised index, warms up on 500 dev
queries and then times every held-out query once, in a permuted order. The timer runs from the query vector in memory
to the retained vector list. The mapping to documents and the quality computation run afterwards, in shared code.
Every system runs single-threaded, pinned to one core on Linux. The index files are read once before each job, so that
the page cache is warm for every system. Our timed call is the production entry point, which also runs JavaScript
orchestration and metadata reads. Its native calls take \nm{postb-native-min}--\nm{postb-native-max}\% of our query
time in the main study and \nm{rep-native}\% (median) in the replication. The JavaScript part is part of the tested
implementation, so our timed call measures the product as deployed, not the native method alone.

\paragraph{Rounds and ratios.} Each held-out job of the main study runs in $R$ rounds, mostly on different machine
instances; $R$ per CPU comes from A/A runs (Appendix~\ref{app:timing}). The latency of a point is the median over
rounds of the per-round median per-query time. A ratio is always \emph{library time divided by our time}, so a ratio
above 1 means that our cascade is faster. Its 95\% interval comes from a bootstrap over rounds. ``Faster'' means that
the whole interval lies above 1, unless we say ``by point estimate''. The replication uses instances as its unit
instead (Section~\ref{sec:replication}).

\begin{center}\fbox{\begin{minipage}{0.96\textwidth}\small
\textbf{Units and notation.}
\emph{Configuration}: one build and search setting of a system.
\emph{Point} (operating point): the configuration frozen for one system, set, model and fraction.
\emph{Family}: one index type of one library, such as FAISS HNSW-SQ8.
\emph{Cell}: one CPU, set and model at one fraction; the unit of the main-study tables.
\emph{Pair}: our point and the point of the dev-fastest library in one cell.
\emph{Round}: one timed pass of a point over the held-out queries.
\emph{Instance}: one cloud machine; the unit of the replication.
\emph{Block}: in the replication, one timed pass of every system of a test on one instance.\\[2pt]
$\fr$: the retained fraction of exact quality (0.99 unless stated).
$S_1$: the stage-1 candidate count of our cascade, its one search knob.
$C$, $H$: the budget of the generator comparison; the generator returns $C$ candidates, and the int8 screen keeps the
best $H$ for rescoring.
$k_v$: the number of vectors each system returns, fixed per set and model so that the exact list holds 10 documents.
$ef$: the search effort of a graph walk.
\end{minipage}}\end{center}

\subsection{The cascade}\label{sec:cascade}

\begin{figure}[t]\centering
\includegraphics[width=\textwidth]{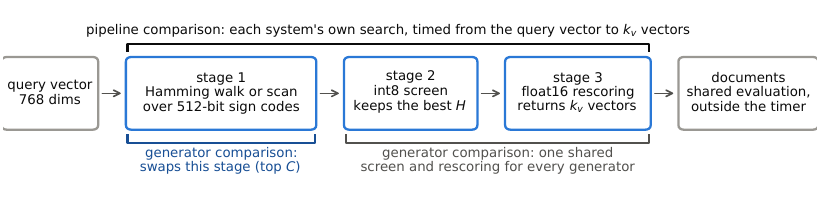}
\caption{\textbf{One cascade, two comparisons.} Our three stages: a Hamming walk or scan over 512-bit sign codes
returns candidates, an int8 screen keeps the best of them, and float16 vectors rescore those. The generator comparison
swaps only the stage-1 generator and keeps the screen and the rescoring fixed. The pipeline comparison times each
library's own search, down to its $k_v$ retained vectors, against our whole cascade.}\label{fig:cascade}
\end{figure}

Our system, \sweet~\cite{sweetsearch_repo}, stores three forms of each vector (Figure~\ref{fig:cascade}). Stage 1
searches 512-bit sign codes of the first 512 dimensions by Hamming distance. It either walks an HNSW
graph~\cite{malkov2020hnsw} built over the codes ($M = 64$, $ef_{\text{construction}} = 800$) or scans all codes
exactly; the product scans up to 150,000 vectors and walks above that. Stage 2 scores the stage-1 candidates with an
int8 dot product over the same 512 dimensions. Stage 3 rescores the best candidates with the full 768-dimensional
vector, stored as float16. In the pipeline comparison the one knob is $S_1$, and the walk starts at
$ef = \max(S_1, 50)$ and adapts its effort per query. The cascade runs in Node.js through a native addon with Hamming
kernels for AVX-512, AVX2 and NEON. In the main study the $S_1$ grid includes values below the product's own floor,
which \nm{ours-below-floor} of our \nm{ret-ours-n} frozen points at $\fr = 0.99$ use; the replication uses only values
that the product runs (Appendix~\ref{app:cascade}).

Stages 2 and 3 only score, prune and reorder what stage 1 admits. This sets a ceiling on retrieval quality that no
rescoring can raise.

\begin{lemma}[Admission ceiling]\label{lem:admission}
For a query $q$, let $A_q$ be the set of documents with at least one vector among the stage-1 candidates, and let
$Q^{*}_q(A_q)$ be the largest value of $Q$ over all rankings of documents from $A_q$. Then
$Q_{\text{sys},q} \le Q^{*}_q(A_q)$. If $q$ has a single relevant document $r_q$, then
$Q_{\text{sys},q} \le \mathbf{1}[r_q \in A_q]$, so the mean of $Q_{\text{sys}}$ over the queries is at most the share of
queries whose relevant document stage 1 admits.
\end{lemma}

\begin{proof}
Stage 2 scores only the stage-1 candidates, and stage 3 rescores only the candidates that stage 2 keeps. The final
ranking therefore holds only documents from $A_q$, and its quality is at most the best quality of any ranking of
$A_q$. With a single relevant document, MRR@10 and nDCG@10 are at most 1, and both are 0 when that document is not in
the ranking.
\end{proof}

The lemma separates the two ways in which the cascade can lose quality: stage 1 can fail to admit a relevant document,
and stages 2 and 3 can rank an admitted one too low. Section~\ref{sec:shared} measures the first part alone.

\subsection{Libraries, sets and machines}\label{sec:libraries}

\paragraph{Libraries.} We compare 16 index families from six libraries (Table~\ref{tab:systems}), with exact float32
search in FAISS as the latency reference. All libraries except ScaNN are built from pinned sources with \texttt{-O3 -march=native}
on each machine and called through their C++ API. ScaNN runs from its published Python wheel through its Python binding, and we do not subtract its
fixed overhead of \nm{scann-ovh-amd}--\nm{scann-ovh-arm}~\us{} per query (Appendix~\ref{app:libraries}). SVS LVQ and LeanVec run on
Intel only, DiskANN has no ARM build, and ScaNN has no macOS wheel.

\begin{table}[t]\centering\footnotesize
\caption{\textbf{Sixteen index families from six libraries.} Compact list; Table~\ref{tab:systems-full} adds the
build grids and the identifiers of the release. ``Refine'': the candidates are rescored with the float32
originals.}\label{tab:systems}
\begin{tabularx}{\textwidth}{llX}\toprule
Family & Library & Index and search\\\midrule
binary flat & FAISS & exact Hamming scan of 512-bit codes, refine\\
binary HNSW & FAISS, USearch & HNSW on 512-bit (FAISS) or 1-bit (USearch) codes, refine\\
HNSW float32 & FAISS, hnswlib & HNSW on float32 vectors\\
HNSW-SQ8 & FAISS & HNSW on 8-bit scalar-quantised vectors, refine\\
HNSW float16, int8 & USearch & HNSW on float16 or int8 vectors\\
IVF-PQ fast scan & FAISS & IVF with 4-bit product quantisation, refine\\
RaBitQ flat, IVF, HNSW & FAISS & RaBitQ codes~\cite{gao2024rabitq} in a flat, IVF or HNSW index, refine\\
Vamana & DiskANN & in-memory Vamana graph\\
Vamana LVQ, LeanVec & SVS & Vamana with LVQ or LeanVec compression (Intel only)\\
ScaNN & ScaNN & brute force, asymmetric hashing, or tree with asymmetric hashing, with and without SOAR\\\midrule
exact & FAISS & exact float32 inner product (the latency reference)\\\bottomrule
\end{tabularx}
\end{table}

\paragraph{Sets and models.} The main study uses seven sets, each embedded with three 768-dimensional models:
CodeRankEmbed~\cite{suresh2025cornstack}, jina-embeddings-v2-base-code~\cite{gunther2023jina2} and
bge-base-en-v1.5~\cite{xiao2024cpack} (Table~\ref{tab:sets}). Five are code search: four sizes of one
query set from the CodeSearchNet test splits in six languages~\cite{husain2019codesearchnet} (GCSN-7k to GCSN-1M,
GCSN being our internal name; the larger corpora add distractor functions) and AdvTest~\cite{lu2021codexglue}. Two are BEIR sets~\cite{thakur2021beir}, FiQA and Quora. The
replication adds two BEIR sets, CQADupStack and a 1M-passage sample of MS MARCO, embedded with bge-base-en-v1.5 only.
One shared function maps each system's retained vectors to documents and computes the quality
(Appendix~\ref{app:sets}).

\begin{table}[t]\centering\footnotesize
\caption{\textbf{Seven main-study sets of 7k to 1M vectors.} Below the rule: the two replication sets. Queries: dev / held-out, split
60/40 with seed 42. The four GCSN sets share one query set. Table~\ref{tab:sets-full} adds document counts and the
bootstrap clusters.}\label{tab:sets}
\begin{tabular}{lllrrl}\toprule
Set & Study & Kind & Vectors & Queries & Metric\\\midrule
GCSN-7k & main & code & \nm{set-gcsn-vec} & \nm{set-gcsn-dev} / \nm{set-gcsn-ho} & MRR@10\\
GCSN-20k & main & code & \nm{set-d20k-vec} & \nm{set-d20k-dev} / \nm{set-d20k-ho} & MRR@10\\
AdvTest & main & code & \nm{set-advtest-vec} & \nm{set-advtest-dev} / \nm{set-advtest-ho} & MRR@10\\
FiQA & main & BEIR & \nm{set-fiqa-vec} & \nm{set-fiqa-dev} / \nm{set-fiqa-ho} & nDCG@10\\
GCSN-140k & main & code & \nm{set-dall-vec} & \nm{set-dall-dev} / \nm{set-dall-ho} & MRR@10\\
Quora & main & BEIR & \nm{set-quora-vec} & \nm{set-quora-dev} / \nm{set-quora-ho} & nDCG@10\\
GCSN-1M & main & code & \nm{set-csn1m-vec} & \nm{set-csn1m-dev} / \nm{set-csn1m-ho} & MRR@10\\\midrule
CQADupStack & replication & BEIR & \nm{set-cqadup-vec} & \nm{set-cqadup-dev} / \nm{set-cqadup-ho} & nDCG@10\\
MS MARCO & replication & BEIR & \nm{set-msmarco1m-vec} & \nm{set-msmarco1m-dev} / \nm{set-msmarco1m-ho} & nDCG@10\\\bottomrule
\end{tabular}
\end{table}

\paragraph{Machines.} We time on five CPUs. Intel Xeon \nm{cpu-intel-model} (Granite Rapids), AMD EPYC \nm{cpu-amd-model} (Zen 5) and AWS
Graviton4 are AWS instances and run the full grid. An AMD EPYC Milan VM and an Apple M3 Max laptop run a reduced grid
with the operating points of AMD and Graviton4 (Appendix~\ref{app:machines}). In the text we call them Intel, AMD,
Graviton4, EPYC Milan VM and M3 Max.

\subsection{Two comparisons}\label{sec:comparisons}

The main study runs two comparisons (Figure~\ref{fig:cascade}). The \emph{generator comparison} asks which candidate
generator works best when everything after generation is the same. Each generator returns its top $C$ vector ids, and
one shared path scores them with the int8 dot product, keeps the best $H$ and rescores those with the float16 vectors.
Its grid declares $C \in \{100, 200, 400, 1000\}$ and $H \in \{50, 100\}$ plus $H = C$, and nothing is selected per
generator. The shared stages are equal in output but not in speed: our addon runs SIMD kernels, the libraries' shared
path scalar code. Section~\ref{sec:mechanism} removes this difference by measurement.

The \emph{pipeline comparison} asks how fast each library's own search is at the same retained quality. Each library
returns its top $k_v$ vectors, with one shared refine routine where a family refines, and every system is selected on
dev at $\fr$. The replication repeats only the pipeline comparison, at $\fr = 0.99$. Appendix~\ref{app:pipeline} lists
how both comparisons depart from a production deployment, in directions that favour either side.

\section{Recall misjudges retrieval quality}\label{sec:recall}

In the main study and on each replication set, recall@10 and retrieval quality disagree in both directions
(Figure~\ref{fig:recall}). Some configurations with low recall keep the retrieval quality, and some with high recall lose
it. Recall@10 here is the share of
the exact top-10 vectors among a system's top-10 retained vectors.

The two measures count different things. Recall counts how many exact neighbours a list keeps, and retrieval quality
depends only on where the relevant documents land. Proposition~\ref{prop:recall} shows that this alone is enough for
a recall gate to fail in both directions. Kuffo et al.~\cite{kuffo2026semantic} report the first direction on
their sets: recall charges a list for missing exact neighbours that are not relevant.

\begin{proposition}[Recall does not decide the quality target]\label{prop:recall}
Let each document have one vector, let each query have a single relevant document, and let exact search rank that
document first. Let $k \ge 2$, let the collection hold at least $2k$ vectors, and let $0 < \fr \le 1$. Then there are
top-$k$ lists with recall@$k = 1/k$ on every query that meet $\fr$, and top-$k$ lists with recall@$k = (k-1)/k$ on
every query that miss $\fr$. Hence, for every gate $g$ with $1/k < g \le (k-1)/k$, the rule ``recall@$k \ge g$''
rejects a configuration that meets $\fr$ and accepts one that misses it.
\end{proposition}

\begin{proof}
Let $E_q$ be the exact top-$k$ vectors of $q$, with the relevant vector $r_q$ first. For the first list, keep $r_q$ in
first place and fill the other $k-1$ places with vectors outside $E_q$. Its recall@$k$ is $1/k$, and
$Q_{\text{sys},q} = Q_{\text{exact},q} = 1$ for MRR@10 and nDCG@10. For the second list, take the $k-1$ vectors of
$E_q$ other than $r_q$ and one vector outside $E_q$. Its recall@$k$ is $(k-1)/k$, and $Q_{\text{sys},q} = 0$. In both
cases $d_q$ is the same for every query, so every bootstrap resample has the same mean and $L(\bar d) = \bar d$. The
first list gives $\bar d = 1 - \fr \ge 0$ and meets $\fr$; the second gives $\bar d = -\fr < 0$ and misses it. A gate
$g$ in the stated range rejects the first list, because $1/k < g$, and accepts the second, because $(k-1)/k \ge g$.
\end{proof}

With $k = 10$, every gate from just above 0.1 up to 0.9 can fail in both directions. The proposition says only what
is possible; the measurements below show what happens on our sets.

\paragraph{Code sets: low recall, full quality (exploratory).} Our result lists are byte-identical on every CPU, so the
\nm{tail-n} CPU--set--model cells of the main study hold \nm{rec-dist-n} distinct operating points of ours.
Of these, \nm{rec-dist-low} have recall@10 between \nm{rec-dist-min} and 0.9, and all \nm{rec-dist-low-meet} keep at
least 99\% of exact retrieval quality on held-out queries by the point estimate. A recall@10 gate at 0.9 would have
rejected every one of them. All of them are code-set points, so this result inherits the exploratory status of the
code sets (Section~\ref{sec:limits}). Document-level recall@10, which compares the top-10 documents instead of the
top-10 vectors, gives the same picture: \nm{recdoc-low} of \nm{recdoc-n} points fall below 0.9, the lowest at
\nm{recdoc-min} (Appendix~\ref{app:checks}). Over the \nm{recfig-main-n} distinct frozen points of ours and of the
dev-fastest libraries, \nm{recfig-main-lowkeep} have recall@10 below 0.9 and keep 99\%, and \nm{recfig-main-himiss},
all of libraries, have recall@10 of at least 0.9 and miss 99\% on held-out queries. In the headline cells, recall@10 of
our points has a minimum of \nm{rec-ours-min} and a median of \nm{rec-ours-med}; for the libraries' points the two
values are \nm{rec-riv-min} and \nm{rec-riv-med}.

\paragraph{Fresh sets: the gap is smaller but runs both ways (post hoc).} The replication sets have one vector per
document and BEIR labels. We computed recall@10 for every dev configuration of every system on them:
\nm{reprec-cqa-n} on CQADupStack and \nm{reprec-msm-n} on MS MARCO. Of these configurations, \nm{reprec-cqa-meet} on CQADupStack and \nm{reprec-msm-meet} on MS
MARCO meet $\fr = 0.99$ by the bound. None of them has recall@10 below 0.9 (lowest \nm{reprec-cqa-min} and
\nm{reprec-msm-min}), so the large recall gaps of the code sets do not replicate on these two sets. A recall gate
still misjudges quality in both directions. A gate at 0.9 admits \nm{reprec-cqa-fail} configurations on CQADupStack and
\nm{reprec-msm-fail} on MS MARCO that miss the quality target. A gate at 0.95 rejects \nm{reprec-cqa-excl95} and
\nm{reprec-msm-excl95} configurations that meet it.

\paragraph{Consequence.} A recall target is not a reliable stand-in for a retrieval-quality target on these sets, in either
direction. Proposition~\ref{prop:recall} shows that the disagreement is possible by construction; we did not measure
which mechanism produces it on our sets, and we state no cause. The protocol of
Section~\ref{sec:protocol} therefore selects every system at a share of exact retrieval quality, which the rest of the
paper uses.

\section{Pre-registered replication at 0.5M to 1M vectors}\label{sec:replication}

The hypothesis of the replication came from the exploratory main study (Section~\ref{sec:scale}): on its large sets
our cascade was faster than the dev-fastest library, and on its small code sets it was slower. We tested the
large-set pattern once, on two sets that no earlier step used, with a corrected harness and rules written before any
replication data existed. The plan and its analysis scripts were public on GitHub at commit \texttt{32d04b0b} before
the first replication timing job, and the selections were frozen with file hashes before any held-out job of each CPU
type (Appendix~\ref{app:repplan}).

\subsection{Design}\label{sec:repdesign}

\paragraph{Sets and systems.} CQADupStack merges the BEIR forums into one corpus. MS MARCO is a seeded sample of 1M
passages that contains every passage judged for any BEIR dev query (Table~\ref{tab:sets},
Appendix~\ref{app:repplan}). Both have one vector per document from bge-base-en-v1.5 and $k_v = 10$.\footnote{The plan
applies the self-match rule of Quora to any query id that is also a corpus id. On MS MARCO it removed one passage for
\nm{sm-n} of the \nm{rep-msm-nq} queries, for every system and for exact search. None of these passages is relevant to
its query, and with the rule off no top-10 list, selection or test result changes (Appendix~\ref{app:checks}).} Ours is
the production cascade, which walks on both sets, at stage-1 sizes that the product itself runs. Each library family
that runs on the CPU has one build, the build most often frozen for that family in the main study. Every family sweeps
its effort ($ef$, DiskANN $L$ or the SVS search window) on the same 11-value grid as our $S_1$, from 50 to 3,000. No
system was tuned on these sets.

\paragraph{Harness corrections.} Library timers compute only the query forms that the family uses. Each job pre-reads
only the files it opens. Each plan file holds every system of one set and round, and it runs on one instance in a
seeded random order. A job with more than 1,000 major page faults in its timed pass runs once more. It is invalid if
the rerun also exceeds 1,000, and its block is then dropped. This \emph{fault rule} applies to every system alike.

\paragraph{Selection and tests.} On dev, each system's point is its fastest configuration that meets $\fr = 0.99$ by
the bound, with latency the median of three dev rounds. The library of each test is the dev-fastest library. Held-out,
each CPU type ran six fresh instances with two blocks each. The latency test is a one-sided $t$-test (5 degrees of
freedom) over the six instance means of log(library time / our time). The quality test is non-inferiority with a
relative margin: $H_0$: mean$(Q_{\text{ours}} - Q_{\text{library}} + 0.005\,Q_{\text{exact}}) \le 0$, one-sided at 0.025,
bootstrapped jointly over queries. Each family of six tests is Holm-corrected at 0.025. A pair counts as ``faster and
not worse'' only if both tests pass. Whether a system keeps 99\% of exact quality is a separate, descriptive question.

\subsection{Frozen points and the grid floor}\label{sec:repfloor}

\begin{figure}[t]\centering
\includegraphics[width=\textwidth]{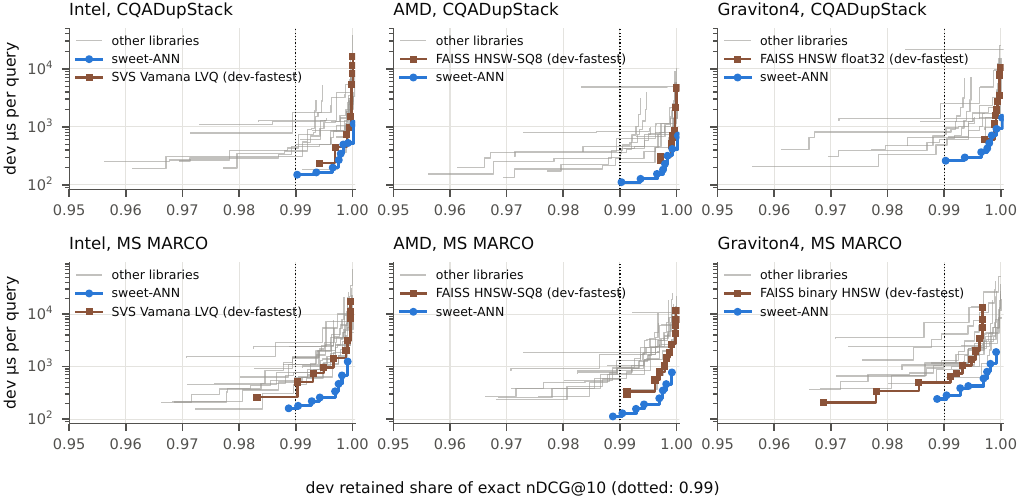}
\caption{\textbf{At 0.99 retained, our curve is fastest in all six panels.} Replication, dev queries: for each system, the fastest dev configuration at
or above each retained share of exact nDCG@10 (median of three dev rounds), from 0.95. Blue: ours; brown: the
dev-fastest library; grey: the other library families. Dotted: $\fr = 0.99$. Our curve starts at the product's stage-1
floor, the libraries' curves at the bottom of the shared effort grid.}\label{fig:pareto}
\end{figure}

Table~\ref{tab:rep} lists the six frozen pairs with every result. The dev-fastest library differs by CPU: SVS Vamana
LVQ on Intel, FAISS HNSW-SQ8 on AMD, and on Graviton4 FAISS HNSW float32 (CQADupStack) and FAISS binary HNSW (MS
MARCO). Only one of the six is a binary HNSW. On MS MARCO our frozen point is the product's shipped default
($S_1 = 400$). Figure~\ref{fig:pareto} shows every dev configuration as a quality--latency curve per system.

On CQADupStack all three dev-fastest libraries sat at the lowest effort of the shared grid (ef or window 50). A post
hoc dev sweep below the grid ran efforts 10 to 50, three rounds on one fresh instance per CPU type, with our frozen
point in the same run. Effort \nm{floor-q-effort} still meets $\fr = 0.99$ for the FAISS HNSW, HNSW-SQ8 and USearch float16 graphs and
is \nm{floor-gain-min}--\nm{floor-gain-max}\X faster than effort 50. Effort \nm{floor-nq-effort} does not meet it, and SVS LVQ has no
qualifying window below 50, so the dev-fastest library would not change on any CPU. Dividing the held-out ratio by the
library's dev gain gives CQADupStack ratios of \nm{floor-adj-amd} on AMD and \nm{floor-adj-arm} on Graviton4, instead
of \nm{rep-ratio-amd-cqadup} and \nm{rep-ratio-arm-cqadup}, and leaves Intel at \nm{floor-adj-intel}. The
pre-registered CQADupStack ratios on AMD and Graviton4 therefore overstate our advantage by about
\nm{floor-gain-amd-r}\X, and ours stays faster. This adjustment is descriptive; the tests use the frozen points.

\begin{table}[t]\centering\scriptsize
\caption{\textbf{Six of six latency tests pass, also preloaded.} Replication, held-out, $\fr = 0.99$,
bge-base-en-v1.5, one query at a time on one core. Library: the dev-fastest library and its frozen effort. Ratio:
library time / our time, geometric mean over six instances, paired bootstrap interval; $p$: one-sided $t$-test; Holm
over the six tests. Preloaded: the post hoc rerun. Retained: share of exact nDCG@10 above its one-sided 97.5\% bound
(descriptive). Non-inf.: the pre-registered quality test after Holm.}\label{tab:rep}
\setlength{\tabcolsep}{1.05pt}
\begin{tabular}{lllrrllrrrl}\toprule
 & & & & \multicolumn{3}{c}{Pre-registered latency} & & \multicolumn{2}{c}{Retained} & \\
\cmidrule(lr){5-7}\cmidrule(lr){9-10}
CPU & Set & Library (effort) & $S_1$ & Ratio & $p$ & Holm & Preloaded & Ours & Library & Non-inf.\\\midrule
Intel & CQADupStack & SVS Vamana LVQ (window 50) & 200 & \rr{1.45}{1.42}{1.47} & $2.5\times10^{-7}$ & pass & \rr{1.41}{1.37}{1.44} & \rb{0.9910}{0.9867} & \rb{0.9935}{0.9899} & fail \\
Intel & MS MARCO & SVS Vamana LVQ (window 150) & 400 & \rr{2.81}{2.71}{2.94} & $4.7\times10^{-8}$ & pass & \rr{2.64}{2.59}{2.70} & \rb{0.9981}{0.9958} & \rb{0.9950}{0.9916} & pass \\
AMD & CQADupStack & FAISS HNSW-SQ8 (ef 50, refine 2) & 200 & \rr{2.13}{2.12}{2.14} & $1.2\times10^{-11}$ & pass & \rr{2.12}{2.10}{2.14} & \rb{0.9910}{0.9867} & \rb{0.9909}{0.9866} & fail \\
AMD & MS MARCO & FAISS HNSW-SQ8 (ef 100, refine 2) & 400 & \rr{2.83}{2.78}{2.87} & $5.3\times10^{-10}$ & pass & \rr{2.75}{2.73}{2.78} & \rb{0.9981}{0.9958} & \rb{0.9972}{0.9946} & pass \\
Graviton4 & CQADupStack & FAISS HNSW float32 (ef 50) & 200 & \rr{2.15}{2.09}{2.23} & $5.8\times10^{-8}$ & pass & \rr{2.07}{2.04}{2.11} & \rb{0.9910}{0.9867} & \rb{0.9912}{0.9870} & fail \\
Graviton4 & MS MARCO & FAISS binary HNSW (ef 300, refine 200) & 400 & \rr{2.43}{2.40}{2.47} & $6.7\times10^{-10}$ & pass & \rr{2.36}{2.31}{2.41} & \rb{0.9981}{0.9958} & \rb{0.9956}{0.9924} & pass \\
 
\bottomrule\end{tabular}
\end{table}

\subsection{Latency: six of six}\label{sec:replat}

\begin{figure}[t]\centering
\includegraphics[width=0.78\textwidth]{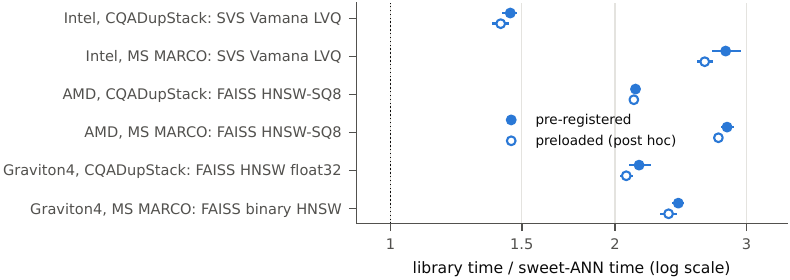}
\caption{\textbf{Six of six, with and without the fault rule.} Replication, held-out: library time / our time per CPU
and set, with the 95\% paired bootstrap interval over the six instances. Filled: the pre-registered tests; open: the
post hoc rerun with our index preloaded into memory. Dotted: parity. Right of it, ours is faster.}\label{fig:forest}
\end{figure}

Our cascade was faster than the dev-fastest library in all \nm{rep-n-w} pre-registered latency tests, and all of them pass after
Holm (Table~\ref{tab:rep}, Figure~\ref{fig:forest}). The ratios range from \nm{rep-min} to \nm{rep-max}, with a
geometric mean of \nm{rep-gm} over the \nm{rep-n-w} tests. The result holds for 0.5M to 1M vectors, one model, three cloud
CPUs, one query at a time and one thread. At the 99th percentile the geometric mean ratio is \nm{rep-p99}, with the
fault rule applied, so our tail was also shorter here than the library's.

\subsection{Page faults, the fault rule and the preloaded rerun}\label{sec:faults}

Our index memory-maps its int8 rows and float16 vectors, while the libraries read their indexes into anonymous memory.
The pre-read before each job loads our files into the page cache, but the operating system can evict pages again
before or during the timed pass, which then reads them back from disk. A server whose index shares the page cache with
other I/O can see the same effect. The post-freeze runs of the main study show this
directly. Every slow round of ours had at least \nm{post-slow-faults-min} major page faults in its timed pass (median
\nm{post-slow-faults-med}), against a median of \nm{post-fast-faults-med} in our other rounds, and no library round was
slow (Appendix~\ref{app:post}).

In the replication the fault rule was the same for every system in form, but in practice it only ever reran or
dropped our jobs. Every job over the limit was ours, on MS MARCO, where our mapped files are largest.
On the rerun, \nm{rep-reruns-pass-w} of the \nm{rep-reruns-w} timed jobs and all \nm{rep-native-reruns} native-clock jobs passed. Only \nm{rep-dropped-w}
block was dropped (\nm{rep-sens-cell}, block 3: \nm{rep-sens-f1} and then \nm{rep-sens-f2} major faults in our timed
pass). With that block put back, the AMD MS MARCO ratio falls to \nm{rep-sens-ratio} and the
one-sided $p$ rises to \nm{rep-sens-p}, which would not pass. That one pre-registered pass therefore depends on the
rule, which treats a job whose index was read from disk during timing as invalid. Its result describes a server whose
index stays in the page cache.

To remove that dependence, we added a product option that reads the int8 rows and the float16 vectors into anonymous
memory at load (\texttt{SS\_HNSW\_PRELOAD=1}; result lists byte-identical to the mapped index). We ran the six tests
again with the same plans, seeds and six fresh instances per CPU type, with every job of ours preloaded. The rerun was
planned and frozen with file hashes before it ran (\texttt{POSTHOCFREEZE.json}), but it follows the replication results
and is post hoc. All \nm{pl-n-w} latency tests pass (Table~\ref{tab:rep}, Figure~\ref{fig:forest}; ratios
\nm{pl-min}--\nm{pl-max}, geometric mean \nm{pl-gm}), with all \nm{pl-blocks} blocks kept, \nm{pl-reruns-w} fault
rerun and \nm{pl-dropped-w} dropped block. The quality tests read the same lists and give the same results
(\nm{pl-qpass-w} of \nm{pl-n-w} pass). Preloading made our query \nm{pl-slow}\% slower (geometric mean). At 1M vectors it
reads about \nm{pl-total-gb}~GB before the first query (int8 rows \nm{pl-int8-gb}~GB, float16 vectors
\nm{pl-f16-gb}~GB), where the mapped index loads lazily. It also keeps that memory anonymous, where the mapping lets the
operating system reclaim pages under memory pressure. The option therefore stays off by default, and the default keeps
its dependence on the page cache (Section~\ref{sec:losses}).

\paragraph{Sensitivity of the latency result.} Three analyses show how the six pre-registered ratios depend on the
protocol. None of them is confirmatory, and the tests above use the frozen protocol.
\begin{itemize}\setlength{\itemsep}{1pt}
\item \emph{Frozen protocol:} \nm{rep-min}--\nm{rep-max}\X; all \nm{rep-n-w} tests pass.
\item \emph{Dropped block put back:} the \nm{rep-sens-cell} ratio falls to \nm{rep-sens-ratio}\X with one-sided
$p = \nm{rep-sens-p}$, so that test would not pass.
\item \emph{Grid floor:} the dev-gain adjustment of Section~\ref{sec:repfloor} gives \nm{floor-adj-amd}\X (AMD) and
\nm{floor-adj-arm}\X (Graviton4) on CQADupStack instead of \nm{rep-ratio-amd-cqadup}\X and
\nm{rep-ratio-arm-cqadup}\X; descriptive, not a new measurement.
\item \emph{Index preloaded (post hoc rerun):} \nm{pl-min}--\nm{pl-max}\X; all \nm{pl-n-w} tests pass
(Table~\ref{tab:rep}).
\end{itemize}

\subsection{Quality}\label{sec:repquality}

\paragraph{Non-inferiority.} Quality non-inferiority to the dev-fastest library passed on MS MARCO on all three CPUs
and failed on CQADupStack on all three (Table~\ref{tab:rep}). On CQADupStack the mean difference to the library is
between $\nm{rep-cqa-diff-min}$ and $\nm{rep-cqa-diff-max}$ nDCG@10. On Intel and Graviton4 the lower bound falls below the
margin of $\nm{rep-cqa-margin}$. On AMD it lies just above it (one-sided $p = \nm{rep-q-p-amd-cqadup}$), and the test
fails only after the Holm correction over the six tests. The joint claim, faster and not worse than the library by more
than 0.5\% of exact quality, holds in \nm{rep-joint-w} of \nm{rep-n-w} pairs, all on MS MARCO.

\paragraph{Retention.} Whether our point keeps 99\% of exact quality is a separate, descriptive question. On MS MARCO
it keeps \nm{rep-share-ours-msm} of exact quality with a bound of \nm{rep-share-ours-msm-lo}, so it meets 99\% by the
bound. On CQADupStack it keeps \nm{rep-share-ours-cqa} by the point estimate with a bound of
\nm{rep-share-ours-cqa-lo}, so it does not meet 99\% by the bound, and neither does any of the three libraries. This
pattern is what selection at the boundary leads to: the fastest configuration that passes on dev sits near the
boundary, so fresh data move it either way (Section~\ref{sec:primary}). On CQADupStack the speed advantage is therefore
shown at a retained quality that is not established at 99\%.

\section{Why the binary walk is faster}\label{sec:mechanism}

This section reports a separate, post hoc result about binary HNSW implementations. It is not part of the replication
of Section~\ref{sec:replication}: only one of the six dev-fastest libraries there is a binary HNSW, and the hardware
counters below compare our walk with FAISS binary HNSW only. At equal settings on the same codes, on sets of 7k to 1M
vectors, our walk is faster than FAISS and USearch binary HNSW. On MS MARCO at a fixed $ef$, FAISS computes slightly fewer
distances than our walk but executes more instructions per distance.

\subsection{Equal settings}\label{sec:equal}

On the seven main-study sets (7k to 1M vectors), at equal settings on the same codes, FAISS and USearch binary HNSW
took \nm{post-eqb-min}--\nm{post-eqb-max}\X as long as our walk to generate candidates (geometric mean \nm{post-eqb-gm},
\nm{post-eqb-n} comparisons). These runs came after the main study's held-out run and used its held-out queries on the
three AWS CPUs, with five rounds and one model per set kind. We added per-query clocks around each stage of the
generator comparison at $C = 400$, $H = 100$. We also built the four library graph families at our build ($M = 64$,
$ef_{\text{construction}} = 800$). Our walk ran at a fixed $ef$, without its adaptive rule, early termination or
huge pages. Each comparison therefore holds the codes, the graph-construction parameters and $ef$ fixed and reads the
generator clock alone. Equal parameters do not make the graphs identical: each library builds its own graph, and we did
not compare their edges. hnswlib and FAISS HNSW walk the same kind of graph with 768-dimensional float32 distances and took
\nm{post-eqf-min}--\nm{post-eqf-max}\X as long (geometric mean \nm{post-eqf-gm}). That gap is mostly the cost of the
distance function, and it buys candidates of higher quality at small budgets (Section~\ref{sec:generators}). All
\nm{post-eq-n} library graph comparisons took longer than our walk.

\subsection{Data structures and counters}\label{sec:counters}

\paragraph{Queues.} Reading the sources shows two differences in the data structures. Our walk keeps its candidate and
result queues as one bucket per integer Hamming distance (0 to 512); because a 512-bit distance has only 513 values, a push is
$O(1)$ and a pop amortised $O(1)$;
FAISS and USearch keep binary heaps. Our exact scan selects the best $C$ from a histogram of the 513 possible distances.
FAISS binary flat keeps a binary heap of size $C$ by default, and its counting variant (\texttt{use\_heap = false})
was not enabled in our harness. A run on the M3 Max measured both differences (held-out, $C = 400$, generator clock,
five rounds, every set with one model per set kind; Table~\ref{tab:mechanism}a). With binary heaps instead of buckets,
our walk takes \nm{mech-hb-fixed}\X as long at fixed $ef$ and \nm{mech-hb-adapt}\X with its adaptive rule. FAISS binary
HNSW at the same build and $ef$ takes \nm{mech-fb}\X as long as our walk with buckets and still \nm{mech-fh}\X as long
as our walk with heaps. On a log scale the queues therefore account for about \nm{mech-share}\% of the gap on the M3
Max, and the rest lies elsewhere. For the flat scan, the counting top-$k$ of FAISS is \nm{mech-flat-hc}\X faster than
its default heap, and our scan is still \nm{mech-flat-co}\X faster than the counting variant. The pipeline comparison
of the main study used the default heap, so it understates what FAISS binary flat can do on the small sets
(Section~\ref{sec:losses}).

\paragraph{Counters.} The hardware counters are consistent with fewer instructions and branch misses per distance in
our walk, not with fewer distances. On MS MARCO dev, with the same codes, $M = 64$ builds and a fixed $ef = 400$,
\texttt{perf stat} counted each process over the full dev split and over one query. Table~\ref{tab:mechanism}b gives
the difference per query. Our walk computes slightly more Hamming distances than FAISS (\nm{perf-ndis-ours} against
\nm{perf-ndis-faiss} per query). FAISS executes \nm{perf-ins-x-intel}--\nm{perf-ins-x-amd}\X as many instructions, has
\nm{perf-br-x-intel}--\nm{perf-br-x-arm}\X as many branch misses and takes \nm{perf-cyc-x-intel}--\nm{perf-cyc-x-amd}\X
as many cycles. That is \nm{perf-ipd-faiss-min}--\nm{perf-ipd-faiss-max} instructions per distance against
\nm{perf-ipd-ours-min}--\nm{perf-ipd-ours-max} for ours, whose count includes its JavaScript call. Our walk filters
visited nodes without branches, scores a whole neighbour list in one batch and keeps bucket queues. The counters are
consistent with these choices, but apart from the queues they do not measure the share of each one
(Appendix~\ref{app:kernels} gives a profile).

\begin{table}[t]\centering\scriptsize
\caption{\textbf{Similar distance counts, fewer instructions.} (a) Generator-time ratios, other system / ours (above 1:
ours is faster). Equal settings: post-freeze, held-out, seven main-study sets, three AWS CPUs, same codes, build and
$ef$. M3 Max: post hoc, held-out, $C = 400$; $n$ = sets. (b) \texttt{perf stat} per query, MS MARCO 1M dev, same
codes, $M = 64$, fixed $ef = 400$; cycles and instructions in millions, branch misses in thousands. Ours includes its
JavaScript call and shared stages; FAISS ran with the ported SIMD shared path.}\label{tab:mechanism}
\begin{tabular}{llrrr}\toprule
\multicolumn{5}{l}{(a) Generator time, ratio to ours}\\\midrule
Comparison & Setting & Geo. mean & Range & $n$\\\midrule
FAISS and USearch binary HNSW / our walk & equal settings & \nm{post-eqb-gm} & \nm{post-eqb-min}--\nm{post-eqb-max} & \nm{post-eqb-n}\\
hnswlib and FAISS HNSW float32 / our walk & equal settings & \nm{post-eqf-gm} & \nm{post-eqf-min}--\nm{post-eqf-max} & \nm{post-eqf-n}\\
our walk with heaps / with buckets, fixed $ef$ & M3 Max & \nm{mech-hb-fixed} & \nm{mech-hb-fixed-min}--\nm{mech-hb-fixed-max} & \nm{mech-n}\\
our walk with heaps / with buckets, adaptive & M3 Max & \nm{mech-hb-adapt} & \nm{mech-hb-adapt-min}--\nm{mech-hb-adapt-max} & \nm{mech-n}\\
FAISS binary HNSW / our walk with buckets & M3 Max & \nm{mech-fb} & \nm{mech-fb-min}--\nm{mech-fb-max} & \nm{mech-n}\\
FAISS binary HNSW / our walk with heaps & M3 Max & \nm{mech-fh} & \nm{mech-fh-min}--\nm{mech-fh-max} & \nm{mech-n}\\
FAISS binary flat, heap / counting top-$k$ & M3 Max & \nm{mech-flat-hc} & \nm{mech-flat-hc-min}--\nm{mech-flat-hc-max} & \nm{mech-n}\\
FAISS binary flat, counting / our scan & M3 Max & \nm{mech-flat-co} & \nm{mech-flat-co-min}--\nm{mech-flat-co-max} & \nm{mech-n}\\\bottomrule
\end{tabular}

\vspace{6pt}
\begin{tabular}{llrrrrr}\toprule
\multicolumn{7}{l}{(b) \texttt{perf stat} per query}\\\midrule
CPU & Walk & Distances & Cycles (M) & Instr. (M) & Br. misses (k) & Instr./distance\\\midrule
Intel & ours, fixed $ef$ & 27,664 & 2.08 & 2.07 & 3.4 & 75 \\
Intel & FAISS binary HNSW & 25,127 & 4.19 & 4.87 & 33.6 & 194 \\
AMD & ours, fixed $ef$ & 27,664 & 1.72 & 1.48 & 2.0 & 53 \\
AMD & FAISS binary HNSW & 25,127 & 7.23 & 4.83 & 33.2 & 192 \\
Graviton4 & ours, fixed $ef$ & 27,664 & 2.13 & 1.88 & 2.2 & 68 \\
Graviton4 & FAISS binary HNSW & 25,127 & 4.21 & 4.98 & 39.8 & 198 \\
 
\bottomrule\end{tabular}
\end{table}

\subsection{Shared stages and the code width}\label{sec:shared}

\paragraph{Common kernels.} With common SIMD kernels in the shared stages, the fastest library generator that keeps
99\% still took \nm{st-next-min}--\nm{st-next-max}\X as long as ours in total, on the two replication sets (0.5M and
1M vectors). In the main study's generator comparison, the libraries' scalar shared path had taken
\nm{post-shared-x-min}--\nm{post-shared-x-max}\X as long as our SIMD kernels (Appendix~\ref{app:compA}). We ported our
SIMD kernels to the libraries' shared C++ path (int8 dot products, float16 widening and 16-row float64 dot products,
with byte-identical retained lists) and ran the generator comparison at $C = 400$ on both replication sets. Our walk
ran preloaded with its production adaptive rule. The library graphs used their replication builds, FAISS binary flat
its counting top-$k$, and every graph an effort of 400 (one instance per CPU type, five rounds;
Appendix~\ref{app:kernels}). The shared stages then cost the libraries \nm{st-shared-min}--\nm{st-shared-max}\X what
they cost ours, so the kernel gap is gone.

\paragraph{The int8 screen.} The int8 screen saves time. We added a switch that skips the int8 stage in both harnesses:
no int8 reads and no sort, and every candidate goes to the float16 rescoring in generator order. Without the screen the
query was slower in \nm{byp-slower} of \nm{byp-n} system--set--CPU cases, ours by
\nm{byp-ours-min}--\nm{byp-ours-max}~\us{}, with the same retained quality. A float16 refine for the libraries changes little: the refining dev-fastest libraries of the
replication changed their time by \nm{f16-tmin}--\nm{f16-tmax}\X and their retained share by at most \nm{f16-qmax}
with float16 rows in the refine step (Appendix~\ref{app:checks}).

\paragraph{Code width.} Wider codes would close most of the small-budget gap of Section~\ref{sec:generators}. Our codes
take the sign of the first 512 of 768 dimensions, and none of the three models reports training for nested dimensions
(Section~\ref{sec:related}). A post hoc check of quality only scanned each code exactly and rescored every candidate
with the float32 cosine, so the code was the only difference: any loss against exact search comes from documents that
the code does not admit, the first part of Lemma~\ref{lem:admission} (Appendix~\ref{app:codeablation}). With 768-bit codes,
\nm{ca-sign768-100} of \nm{ca-cells} set--model cells meet $\fr = 0.99$ by the bound at $C = 100$, against
\nm{ca-sign512-100} with our 512-bit codes, and \nm{ca-sign768-400} against \nm{ca-sign512-400} at $C = 400$. The gain
is largest for bge-base-en-v1.5 on the code sets and for FiQA. A random orthogonal rotation before the 512-bit cut does
not recover it (\nm{ca-rot512-100} cells at $C = 100$), while keeping all dimensions does; one rotation does not rule out
a learned one. A 768-bit code costs 50\% more code memory and Hamming work per candidate, and we did not time it. It is
the first change we would test in the product.

\section{Scale regimes (7k to 1M vectors) and costs}\label{sec:scale}

The main study maps where the cascade is faster across seven sets from 7k to 1M vectors, three models and five CPUs,
and every speed result in it is exploratory. Our production defaults were tuned earlier on the GCSN-7k code queries,
and dev and held-out code queries share repositories. The ratio statistic, the median over rounds, was chosen after
the held-out results were seen: with the mean of log round medians that the first reporting script used, the large-set
geometric mean is \nm{sens-meanlog-large} instead of \nm{gm-large} (Appendix~\ref{app:ratiostat}). Slow rounds of our
memory-mapped index also widen some intervals (Section~\ref{sec:faults}). Only the primary quality tests of
Section~\ref{sec:primary} are confirmatory. All numbers are held-out: \nm{B-distinct} distinct frozen points of the
pipeline comparison (\nm{B-records} point--fraction rows) and \nm{A-records} rows of the generator comparison, of which \nm{A-scanrows} repeat the walk above
150k vectors and are left out.

\subsection{Generator comparison}\label{sec:generators}

Under one shared screen and rescoring, one of our generators is the fastest of those that keep 99\% of exact quality
(exploratory, 7k to 1M vectors). At small budgets, however, only float32 graphs keep 99\% on some model--set pairs. At
$C = 400$ and $H = 100$, with one model per set kind and each generator at its smaller declared effort, one of our two
generators is the fastest in all \nm{A-oursbest} of \nm{A-n} CPU--set cells. The next generator takes
\nm{A-min}--\nm{A-max}\X as long (geometric mean \nm{A-gm}; Appendix~\ref{app:compA}). Part of this margin is our faster
SIMD implementation of the shared stages, which Section~\ref{sec:shared} removes by measurement. Over the full grid of
\nm{Aall-n} cells of CPU, set, model and budget, whenever one of our generators keeps 99\%, it is the fastest that does
(\nm{Aall-exc} exceptions). In \nm{Aonly-small} of the \nm{Atot-small} cells with $C \le 200$, however, only library
generators keep 99\%, mostly on code sets with bge-base-en-v1.5 and on FiQA with CodeRankEmbed. There the float32
graphs of hnswlib and FAISS, whose candidates come from full-precision distances, keep 99\% where our 512-bit sign
codes do not. The post hoc code ablation of Section~\ref{sec:shared} shows that 768-bit codes would close most of this
gap.

\subsection{Pipeline comparison by size band}\label{sec:sizeband}

\begin{figure}[t]\centering
\includegraphics[width=\textwidth]{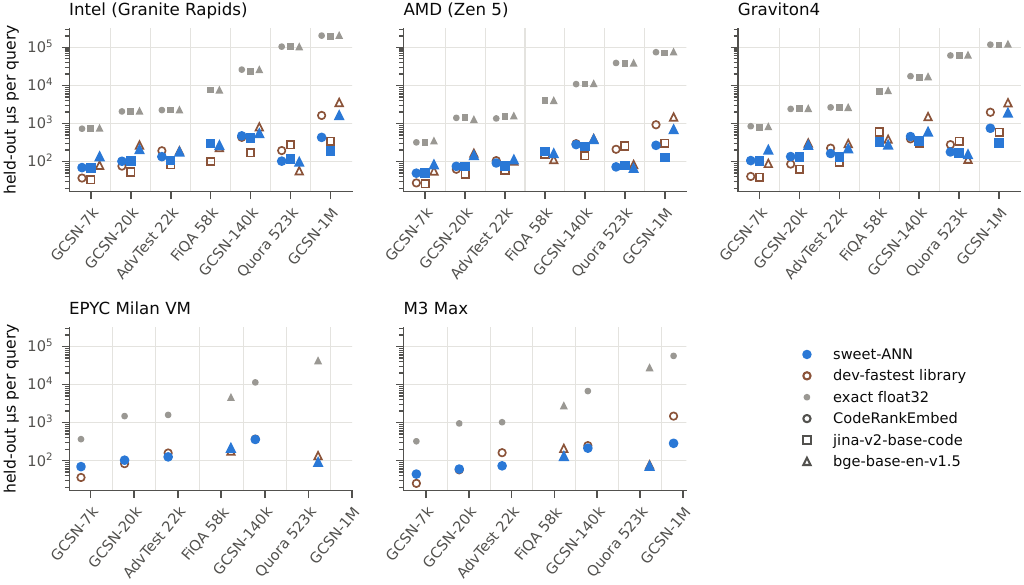}
\caption{\textbf{The advantage depends on corpus size.} Main-study pipeline comparison, held-out, $\fr = 0.99$, per CPU
(exploratory): our cascade (blue), the dev-fastest library (open, brown) and exact float32 search (grey), \us{} per
query on a log scale. One column per set, ordered by size and not joined: the sets differ in data, queries, model and
$k_v$, not only in size. Marker shape: model. The EPYC Milan VM and the M3 Max run a reduced grid.}\label{fig:size}
\end{figure}

The advantage depends on corpus size: at $\fr = 0.99$ our cascade is faster than the dev-fastest library in most
large-set cells and slower in most small code-set cells (Table~\ref{tab:sizeband}, Figure~\ref{fig:size};
exploratory). On the large sets (Quora and GCSN-1M, 0.5M to 1M vectors) ours is faster in \nm{faster-large} of
\nm{n-large} cells and slower in \nm{slower-large}, with a geometric mean of \nm{gm-large}. The dev-fastest libraries
there are graph indexes. On the middle sets (FiQA and GCSN-140k) the result is mixed, with a geometric mean of
\nm{gm-mid}. On the small code sets (7k to 22k vectors) ours is slower in \nm{slower-small} of \nm{n-small} cells, with
a geometric mean of \nm{gm-small}. The dev-fastest library there is usually FAISS binary flat, an exact Hamming scan of
the same 512-bit codes followed by float refine, in C++. Over all \nm{gmn-all-099} cells the geometric mean is
\nm{gm-all-099}. Set size is confounded with set, model and $k_v$, so we do not attribute the pattern to size alone,
and the four GCSN sets are four sizes of one query set. As the target loosens, the libraries gain: over the
\nm{common-n} cells with a pair at all three fractions, the geometric mean is \nm{common-gm-098} at $\fr = 0.98$,
\nm{common-gm-099} at 0.99 and \nm{common-gm-0995} at 0.995 (Appendix~\ref{app:fractions}).

\begin{table}[t]\centering\footnotesize
\caption{\textbf{Faster on the large sets, slower on the small ones.} Main-study pipeline comparison, held-out,
$\fr = 0.99$, every CPU (exploratory). Cells: CPU, set and model. Faster and slower: the whole 95\% interval of the
ratio library / ours lies above or below 1. Geo. mean and range: of the ratio over the cells. Last column: the most
frequent dev-fastest library and its count.}\label{tab:sizeband}
\setlength{\tabcolsep}{3.5pt}
\begin{tabular}{lp{2.3cm}rrrrll}\toprule
Band & Sets & Cells & Faster & Slower & Geo. mean & Range & Most frequent dev-fastest library\\\midrule
large & Quora, GCSN-1M & \nm{n-large} & \nm{faster-large} & \nm{slower-large} & \nm{gm-large} & \nm{min-large}--\nm{max-large} & \nm{typ-large}\\
middle & FiQA, GCSN-140k & \nm{n-mid} & \nm{faster-mid} & \nm{slower-mid} & \nm{gm-mid} & \nm{min-mid}--\nm{max-mid} & \nm{typ-mid}\\
small & GCSN-7k, GCSN-20k, AdvTest & \nm{n-small} & \nm{faster-small} & \nm{slower-small} & \nm{gm-small} & \nm{min-small}--\nm{max-small} & \nm{typ-small}\\\midrule
all & seven sets & \nm{gmn-all-099} & \nm{faster-all} & \nm{slower-all} & \nm{gm-all-099} & \nm{min-all}--\nm{max-all} & \nm{typ-all}\\\bottomrule
\end{tabular}
\end{table}

\subsection{Primary quality tests}\label{sec:primary}

Quality non-inferiority to the dev-fastest library passed in \nm{nprimarypass} of the \nm{nconfirm} confirmatory pairs
after Holm, and it failed for FiQA with bge-base-en-v1.5 on Intel (Table~\ref{tab:primary}). The \nm{nprimary} primary
pairs were fixed on dev: one per AWS CPU, confirmatory set (Quora, FiQA) and model, at $\fr = 0.99$ in the pipeline
comparison. FiQA with CodeRankEmbed has none, because our cascade did not reach $\fr$ there on dev. Following the plan,
the \nm{ndescr} pairs whose power on dev was below 0.8 (FiQA with bge-base-en-v1.5 on AMD and Graviton4) are
descriptive (Appendix~\ref{app:power}). The test uses an absolute margin $\delta = \nm{delta}$ in MRR@10 or nDCG@10,
fixed before any output-changing work. The FiQA failure has an observed difference of $\nm{prim-fail-diff}$ on
\nm{prim-fail-nq} held-out queries. With exact nDCG@10 between \nm{qexact-min} and \nm{qexact-max} over the pairs,
$\delta$ allows losses of \nm{delta-pct-min}--\nm{delta-pct-max}\% of exact quality. A pass therefore shows that ours
is not much worse than the library, not that either keeps 99\% of exact quality; the ``Meets'' column answers that
question separately. Some pairs repeat one quality comparison, so Holm over the pairs is conservative
(Appendix~\ref{app:power}). On latency, which is descriptive here, ours is faster in \nm{nprimaryfaster} pairs and slower in
\nm{nprimaryslower}. Two of the slower pairs compare against a library point that misses $\fr$ on held-out (FiQA with
jina: SVS LVQ on Intel and hnswlib on AMD), so they are not at matched quality.

\paragraph{Re-test of the dev points.} The fastest configuration that passes on dev sits near the boundary, so fresh
data move it either way. Every frozen point met its fraction on dev by the bound. On held-out queries at $\fr = 0.99$,
all \nm{ret-ours-n} of our points meet it by the point estimate and \nm{ret-ours-bound}
(\nm{ret-ours-boundpct}\%) by the bound. Of the \nm{ret-riv-n} library points, \nm{ret-riv-point}
(\nm{ret-riv-pointpct}\%) meet it by the point estimate and \nm{ret-riv-bound} (\nm{ret-riv-boundpct}\%) by the bound.
We report this re-test and do not re-select.

\begin{table}[t]\centering\scriptsize
\caption{\textbf{\nm{nprimarypass} of \nm{nconfirm} confirmatory quality tests pass; FiQA fails on Intel.} Primary
pairs, fixed on dev, $\fr = 0.99$, main-study pipeline comparison, held-out. Ratio: library / our latency (median over
rounds, 95\% bootstrap interval over rounds; descriptive). Meets: point estimate / bound, for ours ; the library. Mean
diff: mean of per-query quality, ours $-$ library, and its one-sided 97.5\% lower bound; non-inferiority at
$\delta = \nm{delta}$, Holm over the \nm{nconfirm} confirmatory pairs; descr.: power below 0.8 on dev,
descriptive.}\label{tab:primary}
\setlength{\tabcolsep}{3pt}
\begin{tabular}{llllrlrrrl}\toprule
CPU & Set & Model & Library & Ratio & Meets & Mean diff & Lower & $p$ & Holm\\\midrule
Intel & FiQA & bge & SVS Vamana LeanVec & \rr{\loss{0.88}}{0.87}{0.91} & yes / no ; yes / yes & -0.0015 & -0.0066 & 0.0852 & fail \\
Intel & FiQA & jina & SVS Vamana LVQ & \rr{\loss{0.34}}{0.33}{0.34} & yes / yes ; no / no & +0.0039 & -0.0001 & $<10^{-4}$ & pass \\
Intel & Quora & CRE & USearch binary HNSW & \rr{1.90}{1.46}{2.46} & yes / no ; yes / no & +0.0019 & -0.0005 & $<10^{-4}$ & pass \\
Intel & Quora & bge & SVS Vamana LeanVec & \rr{\loss{0.59}}{0.03}{0.68} & yes / yes ; yes / yes & +0.0039 & +0.0018 & $<10^{-4}$ & pass \\
Intel & Quora & jina & FAISS binary HNSW & \rr{2.42}{1.98}{3.16} & yes / yes ; yes / yes & +0.0008 & -0.0009 & $<10^{-4}$ & pass \\
AMD & FiQA & bge & FAISS IVF-PQ fast scan & \rr{\loss{0.69}}{0.68}{0.71} & yes / no ; yes / yes & -0.0013 & -0.0061 & 0.0650 & descr. \\
AMD & FiQA & jina & hnswlib & \rr{\loss{0.84}}{0.82}{0.86} & yes / yes ; no / no & +0.0092 & +0.0012 & $<10^{-4}$ & pass \\
AMD & Quora & CRE & USearch binary HNSW & \rr{2.90}{2.85}{2.94} & yes / no ; yes / no & +0.0019 & -0.0005 & $<10^{-4}$ & pass \\
AMD & Quora & bge & FAISS RaBitQ-HNSW & \rr{1.24}{1.21}{1.31} & yes / yes ; no / no & +0.0077 & +0.0049 & $<10^{-4}$ & pass \\
AMD & Quora & jina & FAISS binary HNSW & \rr{3.22}{0.71}{3.29} & yes / yes ; yes / yes & +0.0008 & -0.0009 & $<10^{-4}$ & pass \\
Graviton4 & FiQA & bge & FAISS IVF-PQ fast scan & \rr{1.41}{1.31}{1.45} & yes / no ; yes / no & +0.0005 & -0.0048 & 0.0200 & descr. \\
Graviton4 & FiQA & jina & FAISS HNSW float32 & \rr{1.86}{1.78}{1.90} & yes / yes ; no / no & +0.0023 & +0.0000 & $<10^{-4}$ & pass \\
Graviton4 & Quora & CRE & FAISS binary HNSW & \rr{1.56}{0.02}{1.82} & yes / no ; yes / no & +0.0005 & -0.0019 & $<10^{-4}$ & pass \\
Graviton4 & Quora & bge & FAISS binary HNSW & \rr{\loss{0.75}}{0.11}{0.81} & yes / yes ; yes / yes & +0.0035 & +0.0014 & $<10^{-4}$ & pass \\
Graviton4 & Quora & jina & FAISS binary HNSW & \rr{2.02}{0.02}{2.22} & yes / yes ; yes / yes & +0.0008 & -0.0009 & $<10^{-4}$ & pass \\
 
\bottomrule\end{tabular}
\end{table}

\subsection{Where the cascade loses}\label{sec:losses}

The losses bound what the results support, so we list all of them here, one per item.

\begin{itemize}\setlength{\itemsep}{1pt}
\item \textbf{Small corpora.} On the small code sets (7k to 22k vectors) the dev-fastest library, usually FAISS binary
flat with its default heap selection (Section~\ref{sec:counters}), is faster in \nm{slower-small} of \nm{n-small}
cells, with ratios down to \nm{min-small} (exploratory). At this size the scan is cheap, so a fixed per-query cost
decides; which part of ours dominates, the int8 stage, the JavaScript orchestration or the metadata reads, is not
established.
\item \textbf{Small candidate budgets.} In \nm{Aonly-small} of \nm{Atot-small} generator-comparison cells with
$C \le 200$, only library generators, mostly float32 graphs, keep 99\% of exact quality (Section~\ref{sec:generators}).
\item \textbf{Specific libraries at scale.} On Quora with bge-base-en-v1.5, SVS Vamana LeanVec on Intel and FAISS
binary HNSW on Graviton4 are faster than ours at $\fr = 0.99$, and SVS is also faster on FiQA on Intel (exploratory;
SVS runs on Intel only).
\item \textbf{Quality on FiQA.} Ours has no operating point with CodeRankEmbed at $\fr = 0.99$, non-inferiority with
bge-base-en-v1.5 fails on Intel, and the two other FiQA--bge pairs had too little power to be confirmatory. With
\nm{prim-fail-nq} held-out queries, the data do not show a loss larger than $\delta$, but they do not exclude one
(Section~\ref{sec:primary}).
\item \textbf{Quality on CQADupStack.} In the replication, non-inferiority failed on all three CPUs, and our point does
not meet 99\% of exact quality by the bound (Section~\ref{sec:repquality}).
\item \textbf{Memory and build.} At 1M vectors on Intel our process holds \nm{mem-ours-intel}~GiB, more than
\nm{mem-smaller-intel} of the \nm{mem-nriv-intel} library points (\nm{mem-rivalmin-intel}--\nm{mem-rivalmax-intel}~GiB).
Our single-threaded build took \nm{build-ours-h}~hours with a peak of \nm{build-ours-peak}~GB, and every library build
took less wall time on \nm{build-threads} threads (Appendices~\ref{app:mem} and~\ref{app:extra}).
\item \textbf{Main-study tail latency.} Over the main-study cells (7k to 1M vectors), the geometric mean ratio at the 99th percentile is \nm{tail-p99}, against
\nm{tail-p50} at the median, so our slowest queries are relatively slower than the libraries'. The cause is not
established. In the replication, with the fault rule, the ratio was \nm{rep-p99}.
\item \textbf{The page cache.} With its default memory-mapped index, our cascade depends on the page cache: in the main
study \nm{slow-ours} of our \nm{rounds-ours} timed rounds were slow, all on Quora and GCSN-1M, and none of the
\nm{rounds-riv} library rounds was. Section~\ref{sec:faults} gives the mechanism and the preload option, which removes
the dependence at \nm{pl-slow}\% more query time; on a developer's laptop, where other programs evict pages, the mapped
default keeps this loss.
\item \textbf{The grid floor.} On CQADupStack the libraries sat at the lowest effort of the shared grid, so the
pre-registered ratios on AMD and Graviton4 overstate our advantage by about \nm{floor-gain-amd-r}\X
(Section~\ref{sec:repfloor}).
\end{itemize}

\section{Limitations, conclusion and availability}\label{sec:end}

\subsection{Limitations}\label{sec:limits}

\paragraph{What the results cover.} We do not claim the fastest ANN method or equal quality. Every result holds for the
tested sets, models and CPUs, within the declared quality margin, and we make no claim beyond 1M vectors. All vectors
have 768 dimensions, and our codes use the sign of the first 512. A post hoc quality check shows that 768-bit codes keep
99\% of exact quality at smaller budgets in more cells, but we did not time them (Section~\ref{sec:shared}). The
confirmatory parts are the \nm{nconfirm} quality comparisons of the main study on Quora and FiQA and the replication on
two BEIR text sets with one model. No code set is in the replication, so no confirmatory claim covers code retrieval.

\paragraph{The code sets are exploratory.} Before this study, the production defaults of our system (stage-1 size,
graph pruning, early stopping) were tuned on GCSN-7k queries, including queries that are held-out here, with the
earlier speed ratio against other libraries as an acceptance check. Dev and held-out code queries also share most
source repositories; the bootstrap resamples repositories, which accounts for this inside a set but not across sets.
The BEIR sets were not used in that tuning.

\paragraph{Machines and measurement.} Every Linux machine is a virtual machine, so page sizes, frequency and neighbour
load are not under our control. Instance-to-instance variation is inside the intervals but was not separated, and
results on bare metal can differ, in particular for the graph walks, whose cost depends on TLB behaviour. The M3 Max
runs unpinned, and the EPYC Milan VM and the M3 Max reuse operating points and run fewer libraries, so their geometric
means are not comparable with those of the AWS CPUs. Every index was built once (seed 42), so variation between
independent builds is not measured, and build cost is indicative only. We time one query at a time on one core:
batched search, multi-threaded search and shared-index throughput are out of scope, and several libraries (FAISS flat
scans, IVF) gain more from batching than graph walks do.

\paragraph{Interfaces and configurations.} Each library is used through the interface we wrapped: the C++ API, or the
Python binding for ScaNN. Another interface, another build of the same library, or parameters outside the declared grids
can be faster. We declared the grids before the dev runs and widened two (IVF probes and ScaNN leaves) on dev, before the freeze, when those families did not
reach the fractions. The refining libraries rescore with float32 originals, while ours uses float16 vectors. A post hoc
float16 refine of the refining replication libraries changed their time by at most \nm{f16-tmax-pct}\%
(Section~\ref{sec:shared}), and the rescoring USearch int8 variant was not tested. The pipeline comparison ran FAISS
binary flat with its default heap selection, which is slower than its counting variant (Section~\ref{sec:counters}). A
FAISS setting we did not find could close part of the gap of Section~\ref{sec:mechanism}; the counting top-$k$ shows
that defaults matter, and we will report any correction.

\paragraph{Engines and our harness.} Search engines that ship binary quantisation with rescoring (Lucene and
Elasticsearch BBQ, Qdrant, Weaviate) are not compared (Section~\ref{sec:related}). Lucene BBQ could be called in process
through its Java API and is the closest production relative of our cascade; its absence is a limitation of the
comparison. Our system runs in Node.js with a native addon, so our timed call includes the language boundary and the
product's orchestration.

\paragraph{Post hoc rules.} The reporting scripts were written after the freeze, and two of their rules changed after
the held-out results were seen: the ratio statistic and the choice of the headline library
(Appendices~\ref{app:ratiostat} and~\ref{app:scripts}). Several analyses that the plan asked for did not run
(Appendix~\ref{app:notrun}).

\subsection{Conclusion}\label{sec:conclusion}

Held to a fixed share of exact-search retrieval quality, our binary cascade answered single queries on 0.5M to 1M vectors,
where it walks an HNSW graph over its codes, with one model on three cloud CPUs, faster than the dev-fastest library in all \nm{rep-n-w} pre-registered tests. It
stayed faster with the index preloaded (post hoc). Faster and non-inferior together held in \nm{rep-joint-w} of
\nm{rep-n-w} tests, all on MS MARCO; on CQADupStack, non-inferiority was not established, and neither our point nor the
selected libraries kept 99\% of exact quality by the held-out bound. Separately, at equal settings on the same codes, FAISS and USearch binary HNSW took longer than our
walk on sets of 7k to 1M vectors, although on MS MARCO our walk computes slightly more distances than FAISS. In the exploratory
main study the advantage depended on corpus size and came with higher memory use and build time, and a recall target
misjudged retrieval quality in both directions there and on the fresh sets. We therefore suggest comparing vector indexes
at a fixed share of exact retrieval quality, chosen on dev data and tested on fresh data, and implementations at equal
distance counts before crediting the algorithm with a speed difference.

\subsection{Availability}\label{sec:availability}

Everything is in the public repository of sweet-search (\url{https://github.com/mrsladoje/sweet-search})~\cite{sweetsearch_repo}, under \texttt{eval/}\allowbreak\texttt{benchmarks/}\allowbreak\texttt{hnsw-rivals/}\allowbreak\texttt{paper}: the harness,
the adapters, the declared grids, the plans, the frozen operating points, the analysis scripts and five freeze records.
\texttt{FREEZE.json} holds the main study (tag \texttt{hnsw-rivals-freeze-}\allowbreak\texttt{2026-10-17-v2}) and \texttt{REPFREEZE.json} the
replication, whose plan was pushed to the public repository at commit \texttt{32d04b0b} before its first timing job
(the push time comes from our own repository log; we have no external timestamp, so ``pre-registered'' here means a plan
fixed with file hashes and pushed before any of its data existed); \texttt{POSTFREEZE.json},
\texttt{MECHFREEZE.json} and \texttt{POSTHOCFREEZE.json} hold the later diagnostics. The release adds the vectors of
every set and model whose source licence allows it (identifiers and the rebuild script for the others, such as the
CodeSearchNet functions, whose licences differ per repository), the splits, the ground truth, every held-out record with its retained lists, and the per-job
timing files. One script, \texttt{reproduce.sh}, checks each freeze record and rebuilds every number, table and figure
of this paper from the released records without rerunning any timing (Appendix~\ref{app:repro}). The harness, the
adapters and the analysis scripts were written with the help of AI coding assistants (Acknowledgments); the authors
reviewed them, and the adapter tests, quality fixtures and bit-identity checks in the release check them. The analysis scripts that produced every number are at commit \texttt{789cbd53}, and the records are archived on Zenodo (\url{https://doi.org/10.5281/zenodo.24983322}).

% Back matter of the arXiv PDF. The MDPI Word file prints the same texts from word/front.json (change both);
% word/prep.py leaves this file out.
\section*{Declarations}

\paragraph{Author contributions.} Conceptualization, M.S.; methodology, M.S.; software, M.S.; validation, M.S.; formal analysis, M.S.; investigation, M.S.; data curation, M.S.; writing---original draft preparation, M.S.; writing---review and editing, M.S. and M.A.; visualization, M.S.; supervision, M.A. Marko Sladojević performed the full software development and benchmark experiments under the academic supervision of Marko Arsenović.

\paragraph{Funding.} This research received in-kind and expense support from PanonIT d.o.o., Novi Sad, Serbia, in the
form of computing hardware and payment of coding-agent and API usage expenses incurred in software development and
benchmark evaluations.

\paragraph{Acknowledgments.} The authors thank PanonIT d.o.o., Novi Sad, Serbia, for supplying computing hardware and
covering the costs of AI-agent use during development and benchmarking. During the preparation of this study, the authors used AI coding assistants (Anthropic Claude Code with Claude Opus models, and OpenAI Codex) to help write the software and the analysis scripts, and Anthropic Claude Opus, OpenAI ChatGPT (GPT-6) and Google Gemini to help draft, review and format the text; all tools were used in their 2026 versions. Every number in the paper is computed from the released raw records by the released scripts. The authors reviewed and edited all output and take full responsibility for the content of this publication.

\paragraph{Conflicts of interest.} M.S. wrote \sweet, one of the tested systems (Section~\ref{sec:intro}); both authors
therefore have an interest in its reported performance. To limit this bias, every system's configuration was selected
on dev queries only and frozen with file hashes before any held-out query ran, and the replication was pre-registered
before any of its data existed. These steps reduce the bias but cannot remove it. PanonIT d.o.o. provided material and
expense support, as disclosed under Funding and Acknowledgments. M.A. holds a management position at PanonIT d.o.o., and M.S. is the son of its founder. The authors declare no other conflicts of interest.

\bibliographystyle{plainurl}
\bibliography{refs}

\appendix
\section{Deviations from the plan}\label{app:deviations}

Tables~\ref{tab:deviations} and~\ref{tab:deviations2} list every departure from the pre-registered plans that we know
of, with when it happened relative to the freeze and to the held-out run, and where its effect is reported.
Appendix~\ref{app:ratiostat} gives the history of the main-study ratio statistic, Appendix~\ref{app:notrun} the planned
analyses that did not run, and Appendix~\ref{app:scripts} the status of the reporting scripts.

\begin{table}[t]\centering\scriptsize
\caption{\textbf{Deviations of the main study.} ``Before freeze'' changes used dev data only.}\label{tab:deviations}
\begin{tabularx}{\textwidth}{p{3.6cm}p{2.1cm}X}\toprule
Deviation & When & Effect and where reported\\\midrule
Our pipeline-comparison grid widened ($S_1$ = 1500, 2000, 3000), because GCSN-1M with bge reached 99\% only at the
grid's top & before freeze, after the first dev sweep & frozen points at these values: GCSN-1M--bge at $\fr = 0.99$ on
all AWS CPUs, GCSN-140k--bge at 0.995, one FiQA point; library effort grids were not widened (IVF probes and ScaNN
leaves were, for coverage) \\
Warm page cache added before each job; only our pipeline-comparison and all generator-comparison dev jobs rerun &
before freeze & library dev selection in the pipeline comparison uses the first sweep; held-out uses the warm protocol
for every system \\
Our pipeline comparison runs below the product's stage-1 floor (a bench-only override) and ties $ef$ to $S_1$ &
declared before freeze & \nm{ours-below-floor} of our \nm{ret-ours-n} frozen points at $\fr = 0.99$ (counted per CPU,
set and model) are configurations the product does not run (Appendix~\ref{app:cascade}) \\
Freeze record rewritten after a run-script change & before any held-out job & file hashes unchanged (commit
f9e04955); record at ab48ad61 \\
EPYC Milan VM and M3 Max: points borrowed from the AMD and Graviton4 shortlists; $R$ from their own A/A runs
(\nm{R-box} and \nm{R-mac}) & after freeze & secondary rows; not comparable with the AWS geometric means
(Section~\ref{sec:limits}) \\
EPYC Milan VM GCSN-1M: only DiskANN ran (disk full) & held-out run & EPYC Milan VM GCSN-1M left out of all tables \\
\nm{repairjobs} held-out jobs re-run after a machine time limit (AMD FiQA--jina, AMD Quora--jina, Intel
GCSN-140k--bge, Intel GCSN-140k--jina, Graviton4 GCSN-140k--jina, Graviton4 FiQA--CRE) & held-out run, same frozen code &
complete records for every planned job (Appendix~\ref{app:freeze}) \\
Reporting code written after the freeze: \texttt{analyze.py}, \texttt{merge\_results.py}, \texttt{paperlib.py},
\texttt{mem\_patch.py}, \texttt{mktex.py}, \texttt{figures.py} & after the held-out run & see the next three rows \\
Ratio statistic: median over rounds with a bootstrap interval; the first reporting script used the mean of log round
medians (Welch $t$) & changed after the held-out results were seen (slow rounds of ours) & both reported
(Appendix~\ref{app:ratiostat}) \\
Headline library: first chosen as the fastest library meeting $\fr$ on held-out; now the library fastest on dev &
changed after the held-out results & dev rule is the plan's; held-out rule not reported \\
Memory on Linux read from the right field; M3 Max memory not reported & after the held-out results &
Appendix~\ref{app:mem} \\
Primary pairs with dev power below 0.8 made descriptive (the plan's rule) & after the held-out results (the rule was
not applied at first) & \nm{ndescr} pairs descriptive \\
Generator comparison: the shared screen and rescoring are bit-identical in output but run in our SIMD kernels for ours
and in a scalar C++ path for the libraries; library graphs $M = 32$, ours $M = 64$ & design, before freeze & ratios
with the rescoring difference removed by estimate (Appendix~\ref{app:compA}); measured in Section~\ref{sec:mechanism} \\
Pipeline comparison: library refine is one harness routine, not each library's own; the library timer includes an
unneeded query conversion & design, before freeze & Appendix~\ref{app:pipeline}; not measured separately \\
Post-freeze experiments: stage clocks in the generator comparison, $M = 64$ library graphs, our walk with fixed $ef$,
page-fault counts, pipeline rerun on Quora and GCSN-1M with native-only clocks and the shipped default; harness changes
add clocks and switches only (record \texttt{POSTFREEZE.json}) & after the held-out run & Sections~\ref{sec:faults}
and~\ref{sec:equal}, Appendix~\ref{app:post}, reported apart \\
\bottomrule
\end{tabularx}
\end{table}

\begin{table}[t]\centering\scriptsize
\caption{\textbf{Deviations of the replication, and the post hoc analyses.} Continued from
Table~\ref{tab:deviations}.}\label{tab:deviations2}
\begin{tabularx}{\textwidth}{p{3.6cm}p{2.1cm}X}\toprule
Deviation & When & Effect and where reported\\\midrule
Replication: CQADupStack files taken from the MTEB copy on Hugging Face (revisions recorded), because the BEIR server
was too slow & before any replication data & same BEIR data; Section~\ref{sec:replication} \\
Replication: plan amended after two pre-run reviews (instance as the unit, equal effort grids, fault rule on the timed
pass, joint quality bootstrap, stratified CQADupStack split) & before any replication timing &
\texttt{REPLICATION\_PLAN.md} history \\
Replication: the first Intel and Graviton4 dev runs hit a 150-minute machine stop and were lost; the same dev jobs ran
again in chunks; Intel and Graviton4 were selected and frozen after AMD & dev phase, before any Intel or Graviton4
held-out job & Section~\ref{sec:replication} \\
Replication: the first freeze commit for Intel and Graviton4 (\texttt{397d2ba4}) left out the held-out plan files;
machines started on empty plans (and, after a cloud API error was read as ``no machines running'', on a second launch)
ran no job and were stopped & before any Intel or Graviton4 held-out job & freeze record completed at
\texttt{08678b52}; every held-out job ran from it \\
Replication: the plan's self-match rule (meant for Quora) also applies to MS MARCO, whose query and passage ids share
one number range; for \nm{sm-n} of \nm{rep-msm-nq} queries one passage is removed for every system and for exact
search & in the plan & none of the removed passages is relevant to its query; with the rule off no top-10 list,
selection or test result changes (Appendix~\ref{app:selfmatch}) \\
Replication: on CQADupStack every dev-fastest library was frozen at the lowest effort of the shared grid (50); a plan
issue, not a departure & in the plan & post hoc sweep below the grid: effort \nm{floor-q-effort} qualifies for \nm{floor-n-lower} of
them, about \nm{floor-gain-amd-r}\X faster (Section~\ref{sec:replication}) \\
Replication: retained-share bounds, the sensitivity with the dropped block and the dev quality--latency curves
(\texttt{rep\_describe.py}, \texttt{rep\_pareto.py}) & after the held-out run & descriptive; the pre-registered tests
are unchanged (Section~\ref{sec:replication}) \\
Main study: equal-settings ratios split by distance type; recall counted per distinct operating point & after the
replication & descriptive (Sections~\ref{sec:recall} and~\ref{sec:equal}) \\
Post hoc, after the replication: MS MARCO self-match check, document-level and replication recall, code ablation
(768-bit codes, rotation; quality only), mechanism check on the M3 Max (bucket queues against heaps, FAISS counting
top-$k$; new search-only FAISS parameter, record \texttt{MECHFREEZE.json}), CQADupStack dev sweep below the effort
grid, laptop example & after the replication & descriptive (Sections~\ref{sec:recall}, \ref{sec:replication},
\ref{sec:counters} and~\ref{sec:shared}, Appendix~\ref{app:repro}) \\
Post hoc, after the replication (second set): the six replication tests with the index preloaded, the generator
comparison with common SIMD kernels and a true int8 bypass, float16 refine for the libraries, \texttt{perf} profiles
(record \texttt{POSTHOCFREEZE.json}); new product option \texttt{SS\_HNSW\_PRELOAD} and bench-only switches & after the
replication & descriptive (Sections~\ref{sec:faults}, \ref{sec:counters} and~\ref{sec:shared}) \\
Not run: two build seeds, isolated build-cost runs, first-100 cold queries, page-policy arms, dTLB counters & --- &
Appendix~\ref{app:notrun} \\\bottomrule
\end{tabularx}
\end{table}

\subsection{The ratio statistic of the main study}\label{app:ratiostat}

The plan named the ratio of median latencies as the main statistic but did not fix how rounds combine. The first
reporting script, written after the freeze, used the mean over rounds of the log round medians. We replaced it with the
median over rounds \emph{after} the held-out results showed slow rounds of our cascade (Section~\ref{sec:faults}). The
choice is post hoc, so we report both, and every main-study latency ratio is exploratory. With the mean of logs, the
geometric means at $\fr = 0.99$ become \nm{sens-meanlog-large} on the large sets (ours faster by point estimate in
\nm{sens-meanlog-large-wins} of \nm{sens-meanlog-large-n} cells), \nm{sens-meanlog-mid} on the middle sets,
\nm{sens-meanlog-small} on the small sets and \nm{sens-meanlog-all} overall. With the median over rounds they are
\nm{sens-median-large}, \nm{sens-median-mid} and \nm{sens-median-small}. The large-set advantage is smaller under the
statistic we first used. The difference comes from the slow rounds, which only our cascade has. The median over rounds
absorbs a single slow round, but in \nm{slow-moved} of our points (all GCSN-1M, in the generator comparison) at least
half of the rounds are slow, and the reported median is then a slow value (Appendix~\ref{app:post}).

\subsection{Planned analyses that did not run}\label{app:notrun}

Native-only timing, the shipped default and stage clocks ran only after the freeze (Section~\ref{sec:equal},
Appendix~\ref{app:post}). Tail latencies and recall@10 are computed from the held-out records
(Sections~\ref{sec:recall} and~\ref{sec:losses}). The plan also asked for variation between independent builds,
isolated build-cost runs, the first 100 cold queries, the memory split into anonymous and file-backed pages with the
huge-page backing, and dTLB counters; these did not run. In the main study no arm removes the int8 stage (the $H = C$
arm still computes and sorts the int8 scores); the post hoc bypass of Section~\ref{sec:shared} measures it on the
replication sets.

\subsection{Status of the reporting scripts}\label{app:scripts}

{\raggedright The reporting scripts (\texttt{analyze.py}, \texttt{merge\_results.py}, \texttt{paperlib.py}, \texttt{mem\_patch.py},
\texttt{mktex.py}, \texttt{figures.py}) were written after the freeze, and two of their rules changed after the
held-out results were seen (the ratio statistic and the choice of the headline library; Table~\ref{tab:deviations}).
They call the frozen quality and statistics code. We release them with the data so that every table can be checked
against the raw records. The freeze record covers the harness, plans and set definitions, but also files unrelated to
this study, and it does not hold binary hashes; those are in each machine's build record.\par}

\section{Protocol details}\label{app:protocol}

This appendix holds the details of the protocol that Section~\ref{sec:protocol} states in short form: the sets and the
evaluation unit, the selection rule and the margin, timing and rounds, the machines, the freeze and its repair
history, the build of our cascade and of the libraries, the two comparisons, the record of the replication plan and
the reproduction scripts.

\subsection{Sets, models and ground truth}\label{app:sets}

Five of the seven main-study sets are code-search sets. Four are built from a six-language subset of the CodeSearchNet
test splits~\cite{husain2019codesearchnet} (Python, JavaScript, Go, Ruby, Java and PHP, loaded from the
\texttt{semeru/code-text-*} mirrors by \texttt{eval/download\_data.py}). GCSN is our internal name for this subset;
it is not the GenCodeSearchNet benchmark of Diera et al.~\cite{diera2023gencodesearchnet}, and the generalisation splits
of that benchmark are not used: GCSN-7k (one vector per function or function chunk), GCSN-20k,
GCSN-140k and GCSN-1M (the same queries over larger corpora; the extra vectors are distractor functions). The fifth is AdvTest
from CodeXGLUE~\cite{lu2021codexglue}. The four sizes of the GCSN queries are scale conditions of one test, not four
tests. Two are BEIR sets~\cite{thakur2021beir}: Quora (questions) and FiQA-2018 (passages).
Table~\ref{tab:sets-full} gives their sizes. Every set is embedded with three 768-dimensional models:
CodeRankEmbed~\cite{suresh2025cornstack}, jina-embeddings-\allowbreak v2-base-code~\cite{gunther2023jina2} and
bge-base-en-v1.5~\cite{xiao2024cpack}. We embedded every set again with every model for this paper, on one GPU, with
pinned model revisions (the model manifests in the release record the revision, prefixes, pooling and precision).

\begin{table}[t]\centering\footnotesize
\caption{\textbf{Sets, full description.} Queries are split once into dev (60\%) and held-out (40\%), seed 42,
stratified by language for the GCSN sets and by forum for CQADupStack. Clusters are the unit of the bootstrap: the
source repository for the GCSN sets, the query for AdvTest and the BEIR sets.}\label{tab:sets-full}
\begin{tabular}{llrrrrl}\toprule
Set & Kind & Vectors & Documents & Dev queries & Held-out queries & Metric\\\midrule
GCSN-7k & code & \nm{set-gcsn-vec} & \nm{set-gcsn-doc} & \nm{set-gcsn-dev} & \nm{set-gcsn-ho} & MRR@10\\
GCSN-20k & code & \nm{set-d20k-vec} & \nm{set-d20k-doc} & \nm{set-d20k-dev} & \nm{set-d20k-ho} & MRR@10\\
AdvTest & code & \nm{set-advtest-vec} & \nm{set-advtest-doc} & \nm{set-advtest-dev} & \nm{set-advtest-ho} & MRR@10\\
GCSN-140k & code & \nm{set-dall-vec} & \nm{set-dall-doc} & \nm{set-dall-dev} & \nm{set-dall-ho} & MRR@10\\
GCSN-1M & code & \nm{set-csn1m-vec} & \nm{set-csn1m-doc} & \nm{set-csn1m-dev} & \nm{set-csn1m-ho} & MRR@10\\
FiQA & BEIR & \nm{set-fiqa-vec} & \nm{set-fiqa-doc} & \nm{set-fiqa-dev} & \nm{set-fiqa-ho} & nDCG@10\\
Quora & BEIR & \nm{set-quora-vec} & \nm{set-quora-doc} & \nm{set-quora-dev} & \nm{set-quora-ho} & nDCG@10\\\midrule
CQADupStack & BEIR & \nm{set-cqadup-vec} & \nm{set-cqadup-doc} & \nm{set-cqadup-dev} & \nm{set-cqadup-ho} & nDCG@10\\
MS MARCO & BEIR & \nm{set-msmarco1m-vec} & \nm{set-msmarco1m-doc} & \nm{set-msmarco1m-dev} & \nm{set-msmarco1m-ho} & nDCG@10\\\bottomrule
\end{tabular}
\end{table}

\paragraph{Ground truth.} For every query, the exact ranking scores every stored float32 vector by cosine similarity
in float64. A document scores the maximum over its vectors. Ties go to the lower document id. For Quora, the document
that is the query itself is removed before the cut, for every system. The exact ranking defines $Q_{\text{exact},q}$,
the per-query quality of exact search.

\paragraph{Evaluation unit.} Every system returns its retained vector list with scores. One shared function maps
vectors to documents (maximum score per document, ties by document id), cuts at 10 and computes MRR@10 (code sets) or
nDCG@10 (BEIR, graded judgements). Missing ranks count as non-relevant. On held-out queries (round 0), our cascade
returned fewer vectors than requested for \nm{short-ours-B}\% of its pipeline-comparison lists, the libraries for none;
in the generator comparison, \nm{short-riv-A}\% of library generator lists and none of ours were short. We checked this
function against \texttt{ir\_measures} on every set (largest absolute difference $\le 10^{-9}$).

\subsection{Quality fractions, selection and the margin}\label{app:selection}

We compare systems at a retained retrieval quality: the fraction $\fr \in \{0.98, 0.99, 0.995\}$ of the quality of exact
search on the same queries. For one system and query, $d_q = Q_{\text{sys},q} - \fr\, Q_{\text{exact},q}$. A
configuration \emph{meets} $\fr$ when the one-sided 97.5\% lower bound of the mean of $d$ is at least 0. The bound comes
from a cluster bootstrap~\cite{efron1993bootstrap,sakai2006bootstrap}: 10,000 resamples of clusters (seed 42), one
shared index matrix per set and split. On dev queries only, for every system and fraction, the operating point is the
fastest configuration of its declared grid that meets $\fr$, judged by one timed round per configuration. Held-out
results report each frozen point once, with two tests of whether it still meets $\fr$: the point estimate
($\bar d \ge 0$) and the bound.

\paragraph{Primary comparisons and their power.} For each AWS CPU and each confirmatory set (Quora, FiQA) and model,
at $\fr = 0.99$ in the pipeline comparison, we compare ours against the library that was fastest at that point on dev.
The test is quality non-inferiority: $H_0$: mean(ours $-$ library) $\le -\delta$ with $\delta = \nm{delta}$ in absolute
MRR@10 or nDCG@10, one-sided $\alpha = 0.025$, cluster bootstrap. With $B = 10{,}000$ cluster-bootstrap means
$m_1,\dots,m_B$ of the per-query difference, a pair passes when the 2.5th percentile of the $m_b$ exceeds $-\delta$, and the
$p$-value used for the Holm correction is $p = (1 + \#\{b : m_b \le -\delta\})/(B + 1)$, the share of resamples at or
below the margin. This $p$ is read from the uncentred bootstrap distribution; it is not a null-centred bootstrap test.
$\delta$ was fixed before any output-changing work. It
is \nm{delta-pct-min}--\nm{delta-pct-max}\% of the exact quality of the set and model, so it is strictest where exact
quality is high. FiQA with CodeRankEmbed has no primary comparison: on dev, our cascade did not reach $\fr = 0.99$
there. Power at a true difference of 0 was estimated from dev differences scaled to the held-out cluster count, and
checked by simulation; it is \nm{powermin-a} to \nm{powermax} (analytic; \nm{powermin-s} lowest by simulation;
Appendix~\ref{app:power}). As the plan requires, a pair with power below 0.8 is reported descriptively. Holm
correction~\cite{holm1979simple} runs over the remaining \nm{nconfirm} confirmatory pairs. In the main study only this
quality test is confirmatory; latency ratios are reported with intervals but are descriptive. Code-set results are
exploratory: their queries were examined in earlier work on the same system, and dev and held-out code queries share
repositories.

\subsection{Timing and rounds}\label{app:timing}

One process runs one (system, build, round). It loads the serialised index (no build in the timed process), warms up
on 500 dev queries, then times every held-out query once, in a permuted order (seed $42 + \text{round}$). The timer
covers the query float vector in memory to the retained vector list: query conversion, candidate generation, transfer
between stages, screens and rescoring. The mapping from vectors to documents runs afterwards, outside the timer, in the
shared evaluation code. In the pipeline comparison, our timed call is the production search entry point, which also
runs its JavaScript orchestration and reads result metadata from its SQLite store; the libraries return ids and scores
only. Text embedding is outside the timer for every system. Every system runs single-threaded. On the Linux machines
each process is pinned to one core. macOS has no core pinning, so M3 Max jobs run unpinned on an otherwise idle
machine. Before each job, the index files are read once so that the page cache is warm for every system. Transparent
huge pages stay at the machine default (\texttt{madvise}). Every Linux timing machine recorded its pinning and tuning
state with each run.

\paragraph{Rounds.} Each CPU repeats every held-out job in $R$ rounds. The rounds run in separate plan files in a
shared queue, so one round of a point usually runs on a different machine instance from the next. $R$ comes from an
A/A run on each machine (the same build as two arms, 5 rounds): we chose the smallest $R$ that gives a 95\% half-width
of 2\% or less for the latency ratio, between 3 and 10. This gave $R = \nm{R-intel}$ (Intel), \nm{R-amd} (AMD),
\nm{R-arm} (Graviton4), \nm{R-box} (EPYC Milan VM) and \nm{R-mac} (M3 Max); the EPYC Milan VM and M3 Max values come
from A/A runs after the freeze. The A/A runs used our cascade only, with both arms in one plan and so usually on one
instance, so they do not include the variation between instances. On AMD the cap of 10 rounds left an expected
half-width of about \nm{aa-hw-amd}\%, above the 2\% target. The reported latency of a point is the median over rounds
of the per-round median per-query time. A ratio is the median over rounds of one system divided by that of the other.
Its 95\% interval is the 2.5th--97.5th percentile over 10,000 bootstrap resamples of the rounds of each system (seed
42). With \nm{R-min} to \nm{R-max} rounds the interval is coarse, and one slow round widens it (Section~\ref{sec:faults}). Some
intervals span almost two orders of magnitude; such an interval carries no information about the ratio. The plan named
the ratio of median latencies as the main statistic but did not fix how rounds combine; Appendix~\ref{app:ratiostat}
gives the history of that choice.

\subsection{Machines}\label{app:machines}

Table~\ref{tab:machines} lists the five CPUs. The three AWS types run the full grid. The EPYC Milan VM and the M3 Max
are \emph{secondary platforms with a reduced grid}: the pipeline comparison for one model per set kind (CodeRankEmbed
for code, bge-base-en-v1.5 for BEIR), the generator comparison at one budget ($C = 400$, $H = 100$), memory and cold
start. Their operating points are not selected on these machines: the EPYC Milan VM uses the frozen points of the AMD
type and the M3 Max those of Graviton4. The M3 Max runs no ScaNN (no macOS wheel), DiskANN or SVS; the EPYC Milan VM
runs no SVS LVQ or LeanVec (Intel only). The EPYC Milan VM has no GCSN-1M results except DiskANN, because its disk
cannot hold the other 1M builds.

\begin{table}[t]\centering\footnotesize
\caption{\textbf{Five CPUs, three of them on AWS.} All Linux machines are virtual machines; the M3 Max is a laptop
on mains power. $R$: rounds per held-out job in the main study.}\label{tab:machines}
\setlength{\tabcolsep}{4pt}
\begin{tabular}{llllr}\toprule
Name & CPU & Instance & ISA used & $R$\\\midrule
Intel & Intel Xeon \nm{cpu-intel-model} (Granite Rapids) & AWS \nm{inst-intel} & AVX-512 (VPOPCNTDQ) & \nm{R-intel}\\
AMD & AMD EPYC \nm{cpu-amd-model} (Zen 5) & AWS \nm{inst-amd} & AVX-512 (VPOPCNTDQ) & \nm{R-amd}\\
Graviton4 & AWS Graviton4 (\nm{cpu-arm-core}) & AWS \nm{inst-arm} & NEON & \nm{R-arm}\\
EPYC Milan VM & \nm{cpu-box-name} (Zen 3) & \nm{cpu-box-ncpu}-vCPU cloud VM & AVX2 & \nm{R-box}\\
M3 Max & Apple M3 Max & laptop, \nm{mac-mem-gb} GB & NEON & \nm{R-mac}\\\bottomrule
\end{tabular}
\end{table}

\subsection{Freeze, held-out discipline and repair}\label{app:freeze}

Before the freeze we used dev queries only. At the freeze we recorded, in \texttt{FREEZE.json}, the SHA-256 of every
harness file, adapter, build script, set definition, split and operating-point file (from the git blobs of the frozen
commit), together with $\delta$, the fractions, the bootstrap settings and $R$. The hashes are those of commit
\texttt{f9e04955}. The freeze record was written again at commit \texttt{ab48ad61} after a change to the cloud run
script (how each machine fetches its builds), before any held-out job ran. Every held-out number in this paper comes
from binaries built from that commit. \nm{repairjobs} held-out jobs (\nm{repairshare} of \nm{hojobs}) were lost when
the first held-out machines reached their hard time limit. We ran them again from the same frozen commit on new
machines, with no change to any plan except the selection of the missing jobs. The script that selects them
(\texttt{make\_repair.py}) gained two options after the freeze. It is the only frozen file that differs
(\texttt{freeze\_check.py}: \nm{freeze-match} of \nm{freeze-files} files match), and it does not run on the timing
machines, whose code bundle is byte-identical to the frozen commit plus the repair plans. The reporting script
(\texttt{analyze.py}) was written after the freeze. It calls the frozen quality and statistics code and applies the
rules above; it does not choose any point.

\subsection{Our cascade: build, kernel tuning and the stage-1 floor}\label{app:cascade}

Stage 1 uses a 512-bit sign code of the first 512 dimensions (L2-normalised before the sign), searched by Hamming
distance, either by a walk on an HNSW graph~\cite{malkov2020hnsw} built over the codes ($M = 64$,
$ef_{\text{construction}} = 800$, single-threaded build) or by an exact scan of all codes. The production code scans
up to 150,000 vectors and walks above that (a fixed cap, so that rankings do not depend on the machine). In the
pipeline comparison our cascade therefore scans on GCSN-7k, GCSN-20k, AdvTest, FiQA and GCSN-140k, and walks on Quora
and GCSN-1M. In the generator comparison both generators run on every set up to the cap; above it, only the walk
exists. The Hamming kernels use AVX-512 \texttt{VPOPCNTDQ} where the CPU has it (Intel and AMD here), AVX2 otherwise,
and NEON on ARM.

\paragraph{Kernel tuning.} A short kernel-tuning phase ended before the dev selection and kept three changes: int8 rows
mapped from the index file (\nm{kt-anon-mb}~MB less anonymous memory at 1M, same speed), the code and int8 widths as
build parameters, and the AVX-512 Hamming path. That path returns byte-identical result lists and cut GCSN-140k scan
time on AMD from \nm{kt-scan-before} to \nm{kt-scan-after}~\us{} and the 1M walk from \nm{kt-walk-before} to
\nm{kt-walk-after}~\us{} (dev, three interleaved rounds). Two other candidate changes gave no gain and were dropped.
Result lists on ARM are byte-identical to x86.

\paragraph{The knob and the stage-1 floor.} In the pipeline comparison the production entry point runs with $k = k_v$
results and one knob: the stage-1 candidate count $S_1$, with the walk's starting effort $ef = \max(S_1, 50)$. The grid
includes values of $S_1$ below the product's own floor for $k$, $\min(400, 1.5\max(40, 10k))$, which a bench-only
setting allows: \nm{ours-below-floor} of our \nm{ret-ours-n} frozen points at $\fr = 0.99$ (counted per CPU, set and
model) use such a value, so they are configurations the shipped product does not run. The shipped default
($S_1 = 400$) has no row of its own in the main study (Appendix~\ref{app:post} gives it for Quora and GCSN-1M). The
cascade runs in Node.js through a native addon; the timer is inside the same process, around the call, which includes
the product's orchestration and metadata reads. The walk adapts its effort per query: after the greedy descent it
scales $ef$ by 0.6 or 1.5 from the quality of the entry point and may stop early; $ef$ is the starting value.

\subsection{Libraries: builds and interfaces}\label{app:libraries}

All libraries except ScaNN, which runs from its published Python wheel, are built from pinned sources with \texttt{-O3 -march=native} on each machine. FAISS runs at its widest
SIMD level for the CPU, hnswlib is also built with \texttt{-ffast-math}, and DiskANN uses its AVX2 kernels on every
x86 CPU. The versions are FAISS~\cite{douze2024faiss} \nm{ver-faiss}, USearch~\cite{vardanian2023usearch} \nm{ver-usearch},
hnswlib~\cite{nmslib2017hnswlib} at a pinned commit, DiskANN~\cite{subramanya2019diskann} at a pinned commit, Intel
SVS~\cite{aguerrebere2023lvq,tepper2024leanvec} \nm{ver-svs} (LVQ and LeanVec run on Intel only) and
ScaNN~\cite{guo2020scann,sun2023soar} \nm{ver-scann} (Python wheel; on ARM in a CPython \nm{ver-scann-py-arm} environment, the only aarch64
build). DiskANN has no ARM build. ScaNN is timed through its Python binding. The binding and wrapper add a fixed cost
per query, which we measured with a one-vector index (\texttt{py\_overhead.py}, 200,000 calls, pinned):
\nm{scann-ovh-intel}~\us{} on Intel, \nm{scann-ovh-amd}~\us{} on AMD and \nm{scann-ovh-arm}~\us{} on Graviton4
(median per call, less the cost of the timer itself). We do not subtract it. Table~\ref{tab:systems-full} lists every family with its build grid.

\begin{table}[t]\centering\footnotesize
\caption{\textbf{Every library family, with its build grid.} $n$ = vectors; IVF lists $\sqrt n$ and $4\sqrt n$. HNSW
builds: $M \in \{16, 32, 64\}$, $ef_{\text{construction}} \in \{200, 800\}$. The identifier is the name in the
release.}\label{tab:systems-full}
\begin{tabularx}{\textwidth}{lllX}\toprule
Family & Identifier & Library & Index and search\\\midrule
FAISS exact & \texttt{faiss\_exact} & FAISS & exact float32 inner product (the latency reference)\\
FAISS binary flat & \texttt{faiss\_bin\_flat} & FAISS & exact Hamming scan of 512-bit codes, float rescoring of a refine pool\\
FAISS binary HNSW & \texttt{faiss\_bin\_hnsw} & FAISS & HNSW on 512-bit codes, refine pool rescored in float\\
FAISS HNSW float32 & \texttt{faiss\_hnsw\_flat} & FAISS & HNSW on float32\\
FAISS HNSW-SQ8 & \texttt{faiss\_hnsw\_sq8} & FAISS & HNSW on 8-bit scalar-quantised vectors, float refine\\
FAISS IVF-PQ fast scan & \texttt{faiss\_ivfpq\_fs} & FAISS & IVF with 4-bit PQ fast scan, float refine\\
FAISS RaBitQ & \texttt{faiss\_rabitq\_flat/ivf/hnsw} & FAISS & RaBitQ~\cite{gao2024rabitq} codes, flat, IVF or HNSW, float refine\\
hnswlib & \texttt{hnswlib\_f32} & hnswlib & HNSW on float32\\
USearch float16, int8 & \texttt{usearch\_f16/i8} & USearch & HNSW on float16 or int8 vectors\\
USearch binary HNSW & \texttt{usearch\_b1\_rescore} & USearch & HNSW on 1-bit codes, float rescoring of a refine pool\\
DiskANN Vamana & \texttt{diskann\_vamana} & DiskANN & in-memory Vamana graph, $R \in \{32, 64, 96\}$, $L \in \{100, 200\}$\\
SVS Vamana LVQ, LeanVec & \texttt{svs\_vamana\_lvq/leanvec} & SVS & Vamana with LVQ or LeanVec compression (Intel only)\\
ScaNN & \texttt{scann} & ScaNN & brute force ($n < 20$k), asymmetric hashing ($n < 100$k), tree + AH with and without SOAR\\\bottomrule
\end{tabularx}
\end{table}

\subsection{Generator comparison: grid and efforts}\label{app:gengrid}

Each generator returns its top $C$ vector ids. One shared C++ path then (1) scores all $C$ with the int8 dot product
and keeps the best $H$ (stable sort; ties keep the generator order), and (2) rescores those $H$ with the full float16
vectors in float64 and orders them. $H = C$ is the arm without int8 filtering (the int8 scores are still computed and
sorted). The budget grid is declared: $C \in \{100, 200, 400, 1000\}$, $H \in \{50, 100\}$ with $C \ge H$, plus
$H = C$. Every generator runs at two efforts per budget: the smallest effort that returns $C$ candidates ($ef = C$ for
graphs) or, for partitions, $\lceil 3\,C\,n_{\text{list}}/n\rceil$ lists (about $3C$ vectors probed), and
twice that. The partition efforts are small. A partition generator returns $C$ candidates but not necessarily good
ones, so its quality in this comparison reflects the effort rule, not the best quality of the method. For our walk,
$ef$ is the starting value of its adaptive rule. Nothing is selected per generator; we report every effort at every
budget. The library graphs of the generator comparison are built once per set and model at the middle of their build
grids ($M = 32$, $ef_{\text{construction}} = 800$ for HNSW graphs; $R = 64$, $L = 200$ for DiskANN; $\sqrt n$ lists
for IVF). Ours uses its production build ($M = 64$, $ef_{\text{construction}} = 800$). The generators are our walk, our
scan, FAISS binary HNSW and binary flat, USearch binary HNSW, hnswlib and FAISS HNSW on float32, FAISS RaBitQ (flat and
IVF), ScaNN and DiskANN.

\paragraph{What is common and what is not.} The screen and the rescoring are common in their \emph{output}: our two
generators run the same steps through our addon kernels, and the shared C++ path gives bit-identical retained lists to
the addon on every dev set, on x86 and ARM. They are not common in \emph{speed}. The libraries' path uses a scalar int8
dot product and a software float16 decoder; our addon uses SIMD kernels with hardware float16 conversion. In addition,
our walk uses a denser graph ($M = 64$ against 32), adapts its effort per query, and is the only process that asks for
transparent huge pages. The main-study generator comparison therefore measures each generator \emph{with its own
implementation of the shared steps}. It runs our generators through the addon and the shared steps in both C++ and the
addon, with bit-identical lists, so the generator times include the language boundary of each system. Appendix~\ref{app:compA} gives the ratios with the rescoring difference removed
by an estimate. The post-freeze equal-settings runs and the post hoc common-kernel runs of
Section~\ref{sec:mechanism} remove these differences by measurement.

\subsection{Pipeline comparison: departures from a production deployment}\label{app:pipeline}

In the pipeline comparison each library uses its own search and returns its top $k_v$ vectors. This is not each
library ``as shipped'': the refine step, the query conversion and our own timed call all depart from a production
deployment, as listed next, and some departures favour one side and some the other. Where a configuration refines
(FAISS binary and quantised indexes, USearch binary HNSW), the refine step is one routine of our harness for all of
them: inner products with the float32 originals and a partial sort, not each library's own refine class. The library
timer also includes one conversion of the query into the binary, int8 and float64 forms that the generator comparison
needs, also for systems that do not use them. This adds a small fixed cost to every library query, which we did not
measure separately (the replication removes it, Section~\ref{sec:replication}). The refine uses float32 originals,
while our cascade rescores with float16 vectors. A float16 refine for FAISS and a rescoring USearch int8 variant exist
but were not in the grid (a post hoc float16 refine check is in Section~\ref{sec:shared}). Our timed call, in turn,
includes JavaScript orchestration and metadata reads that the libraries do not do. $k_v$ is fixed per set and model on
dev: the smallest number of vectors at which the exact vector list holds 10 distinct documents for at least 99.9\% of
dev queries (Quora systems return $k_v + 1$ for the self-match). It ranges from \nm{kv-min} (BEIR) to \nm{kv-max}
(GCSN-7k with bge-base-en-v1.5). Each family's dev grid sweeps its search effort (and refine depth where it has one).
The operating point at each fraction is the fastest point that meets it on dev. The pipeline comparison asks: tuned on
the same dev queries, how fast is each library's search at the same retained quality, inside this harness?

\subsection{Replication: plan record and set construction}\label{app:repplan}

\paragraph{Plan record.} The plan, \texttt{REPLICATION\_PLAN.md}, was committed at \texttt{32d04b0b} (2026-10-19, 00:06
CEST) together with the analysis scripts. It was on the public GitHub repository by 00:18 CEST, five hours before the
first replication timing job (05:26 CEST). The plan was not filed with an external registry, so the commit and push
times are the record. Two independent pre-run reviews were applied to it before the first timing run
(\texttt{518921fe}), and the git history records every change. The dev selections and held-out plans were frozen with
file hashes in \texttt{REPFREEZE.json} before any held-out job of the CPU type ran (\texttt{b2c16aba} for AMD,
\texttt{08678b52} for Intel and Graviton4). The held-out analysis (\texttt{rep\_analyze.py}) ran once, unchanged. A rewrite of the repository's history on 4 November 2026
gave every commit cited in this paper a new identifier with the same file tree and commit time. At the time of the runs
the replication commits above were \texttt{6e4f9c42}, \texttt{804439f0}, \texttt{74e8c4b5}, \texttt{6199b3a4} and
\texttt{4740606a}, and the main-study commits of Appendix~\ref{app:freeze} were \texttt{4a0d8842} and \texttt{f57533b0};
the freeze records name \texttt{4a0d8842}.

\paragraph{Set construction.} \emph{CQADupStack}: all \nm{set-cqadup-forums} BEIR forums merged into one corpus of \nm{set-cqadup-doc} documents (ids
prefixed by forum, relevance only within a forum), \nm{rep-cqa-nq} queries split 60/40 (seed 42) \emph{within each
forum}, so both splits hold every forum: \nm{rep-cqa-ndev} dev and \nm{rep-cqa-nho} held-out queries. \emph{MS MARCO
1M}: every passage judged for any of the \nm{rep-msm-nq} BEIR dev queries (\nm{set-msm-judged} passages), plus a seeded uniform
sample (Fisher--Yates, seed 42, over the sorted ids) of the other \nm{set-msm-others} passages, \nm{set-msmarco1m-doc} passages in all; the
\nm{rep-msm-nq} queries split \nm{rep-msm-ndev} dev and \nm{rep-msm-nho} held-out. One vector per document, embedded
with bge-base-en-v1.5 (pinned revision); $k_v = 10$ on both sets.

\paragraph{Frozen points with dev latency.} Table~\ref{tab:rep-points} lists the frozen points of the six tests with
the dev latency that selected them.

\begin{table}[t]\centering\scriptsize
\caption{\textbf{The replication's frozen points, with dev latency.} Dev, $\fr = 0.99$. Effort: stage-1 size $S_1$ for
ours; $ef$, or the SVS search window, for the library. Dev latency is the median of three rounds.}\label{tab:rep-points}
\setlength{\tabcolsep}{1.5pt}
\begin{tabular}{lllrlrr}\toprule
CPU & Set & Library (build) & Effort & Ours $S_1$ & Library dev \us{} & Ours dev \us{}\\\midrule
Intel & CQADupStack & SVS Vamana LVQ (degree 64) & window 50 & 200 & 237 & 164 \\
Intel & MS MARCO & SVS Vamana LVQ (degree 64) & window 150 & 400 & 746 & 257 \\
AMD & CQADupStack & FAISS HNSW-SQ8 ($M$ 64, efC 800) & ef 50, refine 2 & 200 & 268 & 127 \\
AMD & MS MARCO & FAISS HNSW-SQ8 ($M$ 64, efC 800) & ef 100, refine 2 & 400 & 544 & 190 \\
Graviton4 & CQADupStack & FAISS HNSW float32 ($M$ 64, efC 800) & ef 50 & 200 & 605 & 296 \\
Graviton4 & MS MARCO & FAISS binary HNSW ($M$ 64, efC 800) & ef 300, refine 200 & 400 & 1038 & 425 \\
 
\bottomrule\end{tabular}
\end{table}

\paragraph{Full replication tables.} Table~\ref{tab:rep} in Section~\ref{sec:replication} merges the three tables
below: the pre-registered latency tests with their block counts and medians (Table~\ref{tab:rep-full}), the quality
tests with the exact quality, the difference to the library and the margin (Table~\ref{tab:rep-q}), and the post hoc
rerun with our index preloaded (Table~\ref{tab:preload}).

\begin{table}[t]\centering\scriptsize
\caption{\textbf{All six pre-registered latency tests pass.} Replication, held-out, latency. Inst.: instances; Blocks:
blocks kept (2 per instance). Ours and Library: median over blocks of the per-block median, \us{}. Ratio: geometric
mean over instances of library / ours, with a paired bootstrap interval over instances. $p$: one-sided $t$-test, 5
degrees of freedom; Holm over the 6 tests at 0.025.}\label{tab:rep-full}
\setlength{\tabcolsep}{3pt}
\begin{tabular}{llllrrrrrl}\toprule
CPU & Set & Library & Inst. & Blocks & Ours \us{} & Library \us{} & Ratio & $p$ & Holm\\\midrule
Intel & CQADupStack & SVS Vamana LVQ & 6 & 12 & 182 & 260 & \rr{1.45}{1.42}{1.47} & $2.5\times10^{-7}$ & pass \\
Intel & MS MARCO & SVS Vamana LVQ & 6 & 12 & 310 & 857 & \rr{2.81}{2.71}{2.94} & $4.7\times10^{-8}$ & pass \\
AMD & CQADupStack & FAISS HNSW-SQ8 & 6 & 12 & 128 & 273 & \rr{2.13}{2.12}{2.14} & $1.2\times10^{-11}$ & pass \\
AMD & MS MARCO & FAISS HNSW-SQ8 & 6 & 11 & 189 & 533 & \rr{2.83}{2.78}{2.87} & $5.3\times10^{-10}$ & pass \\
Graviton4 & CQADupStack & FAISS HNSW float32 & 6 & 12 & 286 & 607 & \rr{2.15}{2.09}{2.23} & $5.8\times10^{-8}$ & pass \\
Graviton4 & MS MARCO & FAISS binary HNSW & 6 & 12 & 475 & 1158 & \rr{2.43}{2.40}{2.47} & $6.7\times10^{-10}$ & pass \\
 
\bottomrule\end{tabular}
\end{table}

\begin{table}[t]\centering\scriptsize
\caption{\textbf{Non-inferior on MS MARCO, not on CQADupStack.} Replication, held-out, quality. Exact: mean nDCG@10
of exact search. Retained: mean($Q_{\text{sys}}$) / mean($Q_{\text{exact}}$), with the one-sided 97.5\% bound of the
selection rule on the same scale in brackets (at least 0.99 means the point meets $\fr$ by the bound; descriptive,
computed after the held-out run). Diff: mean of per-query ($Q_{\text{ours}} - Q_{\text{library}}$) and its one-sided
97.5\% lower bound. Margin: $-0.005$ mean($Q_{\text{exact}}$). $p$ and Holm: the pre-registered non-inferiority
test.}\label{tab:rep-q}
\setlength{\tabcolsep}{3pt}
\begin{tabular}{llrllrrrrl}\toprule
CPU & Set & Exact & Retained, ours & Retained, library & Diff & Lower & Margin & $p$ & Holm\\\midrule
Intel & CQADupStack & 0.4171 & 0.9910 [0.9867] & 0.9935 [0.9899] & -0.0010 & -0.0031 & -0.0021 & 0.1584 & fail \\
Intel & MS MARCO & 0.7033 & 0.9981 [0.9958] & 0.9950 [0.9916] & +0.0021 & -0.0003 & -0.0035 & $<10^{-4}$ & pass \\
AMD & CQADupStack & 0.4171 & 0.9910 [0.9867] & 0.9909 [0.9866] & +0.0000 & -0.0020 & -0.0021 & 0.0207 & fail \\
AMD & MS MARCO & 0.7033 & 0.9981 [0.9958] & 0.9972 [0.9946] & +0.0006 & -0.0016 & -0.0035 & $2.0\times10^{-4}$ & pass \\
Graviton4 & CQADupStack & 0.4171 & 0.9910 [0.9867] & 0.9912 [0.9870] & -0.0001 & -0.0022 & -0.0021 & 0.0283 & fail \\
Graviton4 & MS MARCO & 0.7033 & 0.9981 [0.9958] & 0.9956 [0.9924] & +0.0017 & +0.0003 & -0.0035 & $<10^{-4}$ & pass \\
 
\bottomrule\end{tabular}
\end{table}

\begin{table}[t]\centering\scriptsize
\caption{\textbf{Preloaded: six of six pass, no fault rerun.} Post hoc: the six replication
latency tests with our index preloaded into anonymous memory, held-out, same plans and test as
Table~\ref{tab:rep-full}. Before: the pre-registered ratio. Faults: jobs rerun by the fault rule.}\label{tab:preload}
\setlength{\tabcolsep}{3pt}
\begin{tabular}{lllrrrrrrlr}\toprule
CPU & Set & Library & Before & Blocks & Ours \us{} & Library \us{} & Ratio & $p$ & Holm & Faults\\\midrule
Intel & CQADupStack & SVS Vamana LVQ & 1.45 & 12 & 199 & 283 & \rr{1.41}{1.37}{1.44} & $7.1\times10^{-7}$ & pass & 0 \\
Intel & MS MARCO & SVS Vamana LVQ & 2.81 & 12 & 333 & 866 & \rr{2.64}{2.59}{2.70} & $2.9\times10^{-9}$ & pass & 0 \\
AMD & CQADupStack & FAISS HNSW-SQ8 & 2.13 & 12 & 125 & 265 & \rr{2.12}{2.10}{2.14} & $3.4\times10^{-10}$ & pass & 0 \\
AMD & MS MARCO & FAISS HNSW-SQ8 & 2.83 & 12 & 192 & 526 & \rr{2.75}{2.73}{2.78} & $5.2\times10^{-11}$ & pass & 0 \\
Graviton4 & CQADupStack & FAISS HNSW float32 & 2.15 & 12 & 310 & 633 & \rr{2.07}{2.04}{2.11} & $4.2\times10^{-9}$ & pass & 0 \\
Graviton4 & MS MARCO & FAISS binary HNSW & 2.43 & 12 & 514 & 1208 & \rr{2.36}{2.31}{2.41} & $7.0\times10^{-9}$ & pass & 0 \\
 
\bottomrule\end{tabular}
\end{table}

\subsection{Reproduction}\label{app:repro}

\paragraph{One entry point.} \texttt{reproduce.sh DATA RES} checks each of the five freeze records against the commit
that wrote it, runs every analysis script in order (main study, post-freeze, replication and the post hoc checks) and
builds this PDF:

\begin{small}\begin{verbatim}
bash reproduce.sh DATA RES
\end{verbatim}\end{small}

\noindent It needs only the released files and a Python environment from the pinned lock file; it reruns no timing.
\texttt{check\_complete.py} confirms that every planned held-out job has a complete record (\nm{hojobs} jobs of the
main study on the three AWS CPUs).

\paragraph{Adding a system.} A new system needs one adapter with the common interface (\texttt{adapters/}\allowbreak\texttt{common.h}:
build, load, search, and return vector ids with scores), its build and search grids in \texttt{grid.py}, and a run of
the dev plans; the selection and analysis scripts need no change. The FAISS adapters
(\texttt{adapters/}\allowbreak\texttt{faiss\_adapters.cpp}) are the worked example.

\paragraph{Rerunning timings.} \texttt{aws/} holds the launch and run scripts for the cloud machines (account values in
a file that is not in the repository), and \texttt{make\_local\_plans.py} makes plans for one local machine.
\texttt{laptop\_example.sh DATA ROOT} is the smallest complete run: it builds our index, FAISS binary flat and exact
search for GCSN-7k with CodeRankEmbed, times them on dev queries in three rounds and prints latency and retained
quality. On the M3 Max it took \nm{laptop-s}~s of wall time after the one-time build of the libraries and the addon.
It reports \nm{laptop-flat}~\us{} per query for FAISS binary flat, \nm{laptop-ours}~\us{} for our frozen point,
\nm{laptop-default}~\us{} for our shipped default and \nm{laptop-exact}~\us{} for exact search, the small-set pattern
of Section~\ref{sec:sizeband}.

% ------------------------------------------------------------------------------------------------ C
\section{Power of the primary comparisons}\label{app:power}

Table~\ref{tab:power} gives the power of each primary pair. Some pairs repeat one quality comparison, because our
result lists are byte-identical on every CPU and the library's frozen configuration is often the same on two or three
CPUs (Quora with jina against FAISS binary HNSW on all three CPUs; Quora with CodeRankEmbed against USearch binary HNSW
on Intel and AMD). The family therefore holds fewer distinct quality tests than pairs, and Holm over the pairs is
conservative for them.

\begin{table}[t]\centering\scriptsize
\caption{\textbf{Power at a true difference of 0 is \nm{powermin-a} to \nm{powermax}.} The \nm{nprimary} primary pairs,
fixed on dev before the freeze: our time and the library's at $\fr = 0.99$ on dev, held-out cluster count, the
cluster-bootstrap standard error of the mean quality difference scaled to held-out, and the power at a true difference
of 0 for $\delta = \nm{delta}$ (analytic and by simulation, 2,000 draws). A pair below 0.8 is
descriptive.}\label{tab:power}
\begin{tabular}{llllrrrrrr}\toprule
CPU & Set & Model & Library & Ours \us{} & Library \us{} & Clusters & SE & Power & Power (sim)\\\midrule
Intel & FiQA & bge & SVS Vamana LeanVec & 271 & 235 & 259 & 0.0015 & 0.92 & 0.83 \\
Intel & FiQA & jina & SVS Vamana LVQ & 295 & 121 & 259 & 0.0001 & 1.00 & 1.00 \\
Intel & Quora & CRE & USearch binary HNSW & 115 & 233 & 4000 & 0.0010 & 1.00 & 1.00 \\
Intel & Quora & bge & SVS Vamana LeanVec & 88 & 49 & 4000 & 0.0012 & 0.99 & 1.00 \\
Intel & Quora & jina & FAISS binary HNSW & 105 & 242 & 4000 & 0.0009 & 1.00 & 1.00 \\
AMD & FiQA & bge & FAISS IVF-PQ fast scan & 162 & 108 & 259 & 0.0023 & 0.59 & 0.62 \\
AMD & FiQA & jina & hnswlib & 217 & 155 & 259 & 0.0012 & 0.98 & 0.84 \\
AMD & Quora & CRE & USearch binary HNSW & 72 & 200 & 4000 & 0.0010 & 1.00 & 1.00 \\
AMD & Quora & bge & FAISS RaBitQ-HNSW & 65 & 83 & 4000 & 0.0014 & 0.96 & 0.98 \\
AMD & Quora & jina & FAISS binary HNSW & 78 & 250 & 4000 & 0.0009 & 1.00 & 1.00 \\
Graviton4 & FiQA & bge & FAISS IVF-PQ fast scan & 266 & 323 & 259 & 0.0019 & 0.74 & 0.75 \\
Graviton4 & FiQA & jina & FAISS HNSW float32 & 314 & 526 & 259 & 0.0003 & 1.00 & 1.00 \\
Graviton4 & Quora & CRE & FAISS binary HNSW & 160 & 268 & 4000 & 0.0010 & 1.00 & 1.00 \\
Graviton4 & Quora & bge & FAISS binary HNSW & 144 & 97 & 4000 & 0.0010 & 1.00 & 1.00 \\
Graviton4 & Quora & jina & FAISS binary HNSW & 176 & 323 & 4000 & 0.0009 & 1.00 & 1.00 \\
 
\bottomrule\end{tabular}
\end{table}

% ------------------------------------------------------------------------------------------------ D
\section{Pipeline comparison per cell}\label{app:fractions}

Tables~\ref{tab:headline099}, \ref{tab:headline098} and~\ref{tab:headline0995} give every cell of the main-study
pipeline comparison at the three fractions, and Table~\ref{tab:fastestrival} names the dev-fastest library of each
cell at $\fr = 0.99$. All of it is exploratory (Section~\ref{sec:scale}).

\paragraph{The same cells at every fraction.} The cells behind each fraction differ, because points exist or meet the
fraction in different cells. Over the \nm{common-n} cells that have a pair at all three fractions, the geometric mean
is \nm{common-gm-098} at $\fr = 0.98$, \nm{common-gm-099} at 0.99 and \nm{common-gm-0995} at 0.995: the libraries gain as
the target loosens.

\paragraph{Per CPU.} Over all CPUs and sets, the geometric mean of the ratio at $\fr = 0.99$ is \nm{gm-all-099}
(\nm{gmn-all-099} cells, ours faster by point estimate in \nm{wins-all-099}). Per CPU it is \nm{gm-intel-099} (Intel),
\nm{gm-amd-099} (AMD), \nm{gm-arm-099} (Graviton4), \nm{gm-box-099} (EPYC Milan VM, reduced grid) and \nm{gm-mac-099}
(M3 Max, reduced grid). At $\fr = 0.995$ it is \nm{gm-all-0995}, but that mean leaves out the \nm{ours-nopoint-0995}
cells where ours has no point, and it includes \nm{ours-miss-0995} cells where our point misses $\fr$ on held-out (of
\nm{cells-0995}; the ``both meet'' row of Table~\ref{tab:headline0995} excludes them). At $\fr = 0.99$ ours has no
point in \nm{ours-nopoint-099} cells (FiQA with CodeRankEmbed). The four code sets GCSN-7k, GCSN-20k, GCSN-140k and
GCSN-1M share one query set, so their cells are four sizes of one test, not four independent tests; the geometric
means are descriptive. On the AWS CPUs the large sets are mostly faster and the small code sets mostly slower, while
some middle cells change sign between CPUs (FiQA with bge: \nm{fiqa-bge-intel} on Intel, \nm{fiqa-bge-amd} on AMD,
\nm{fiqa-bge-arm} on Graviton4).

\headlinetable{0.99}{099}
\headlinetable{0.98}{098}
\headlinetable{0.995}{0995}

\begin{table}[t]\centering\scriptsize
\caption{\textbf{The dev-fastest library of each cell.} The library that was fastest on dev at $\fr = 0.99$, in each
cell of Table~\ref{tab:headline099}.}\label{tab:fastestrival}
\setlength{\tabcolsep}{1.5pt}
\begin{tabular}{ll*{5}{l}}\toprule
Set & Model & Intel & AMD & Graviton4 & EPYC Milan VM & M3 Max \\\midrule
GCSN-7k & CRE & \tiny FAISS binary flat & \tiny FAISS binary flat & \tiny FAISS binary flat & \tiny FAISS binary flat & \tiny FAISS binary flat \\
GCSN-7k & jina & \tiny FAISS binary flat & \tiny FAISS binary flat & \tiny FAISS binary flat &  &  \\
GCSN-7k & bge & \tiny FAISS binary flat & \tiny FAISS binary flat & \tiny FAISS binary flat &  &  \\
GCSN-20k & CRE & \tiny FAISS binary flat & \tiny FAISS binary flat & \tiny FAISS binary flat & \tiny FAISS binary flat & \tiny FAISS binary flat \\
GCSN-20k & jina & \tiny FAISS binary flat & \tiny FAISS binary flat & \tiny FAISS binary flat &  &  \\
GCSN-20k & bge & \tiny FAISS IVF-PQ fast scan & \tiny FAISS IVF-PQ fast scan & \tiny FAISS binary flat &  &  \\
AdvTest & CRE & \tiny FAISS IVF-PQ fast scan & \tiny FAISS IVF-PQ fast scan & \tiny FAISS binary flat & \tiny FAISS IVF-PQ fast scan & \tiny FAISS binary flat \\
AdvTest & jina & \tiny SVS Vamana LeanVec & \tiny FAISS IVF-PQ fast scan & \tiny FAISS binary flat &  &  \\
AdvTest & bge & \tiny FAISS IVF-PQ fast scan & \tiny FAISS IVF-PQ fast scan & \tiny FAISS IVF-PQ fast scan &  &  \\
FiQA & jina & \tiny SVS Vamana LVQ & \tiny hnswlib & \tiny FAISS HNSW float32 &  &  \\
FiQA & bge & \tiny SVS Vamana LeanVec & \tiny FAISS IVF-PQ fast scan & \tiny FAISS IVF-PQ fast scan & \tiny FAISS IVF-PQ fast scan & \tiny FAISS IVF-PQ fast scan \\
GCSN-140k & CRE & \tiny FAISS binary flat & \tiny FAISS binary flat & \tiny FAISS binary flat & \tiny FAISS binary flat & \tiny FAISS binary flat \\
GCSN-140k & jina & \tiny USearch binary HNSW & \tiny USearch binary HNSW & \tiny FAISS binary flat &  &  \\
GCSN-140k & bge & \tiny FAISS IVF-PQ fast scan & \tiny FAISS IVF-PQ fast scan & \tiny FAISS IVF-PQ fast scan &  &  \\
Quora & CRE & \tiny USearch binary HNSW & \tiny USearch binary HNSW & \tiny FAISS binary HNSW &  &  \\
Quora & jina & \tiny FAISS binary HNSW & \tiny FAISS binary HNSW & \tiny FAISS binary HNSW &  &  \\
Quora & bge & \tiny SVS Vamana LeanVec & \tiny FAISS RaBitQ-HNSW & \tiny FAISS binary HNSW & \tiny FAISS RaBitQ-HNSW & \tiny FAISS binary HNSW \\
GCSN-1M & CRE & \tiny SVS Vamana LVQ & \tiny FAISS HNSW-SQ8 & \tiny FAISS binary HNSW &  & \tiny FAISS binary HNSW \\
GCSN-1M & jina & \tiny USearch binary HNSW & \tiny FAISS HNSW-SQ8 & \tiny USearch binary HNSW &  &  \\
GCSN-1M & bge & \tiny FAISS HNSW float32 & \tiny FAISS HNSW-SQ8 & \tiny FAISS HNSW float32 &  &  \\
 
\bottomrule\end{tabular}
\end{table}

% ------------------------------------------------------------------------------------------------ E
\section{Generator comparison per CPU}\label{app:compA}

\begin{figure}[t]\centering
\includegraphics[width=\textwidth]{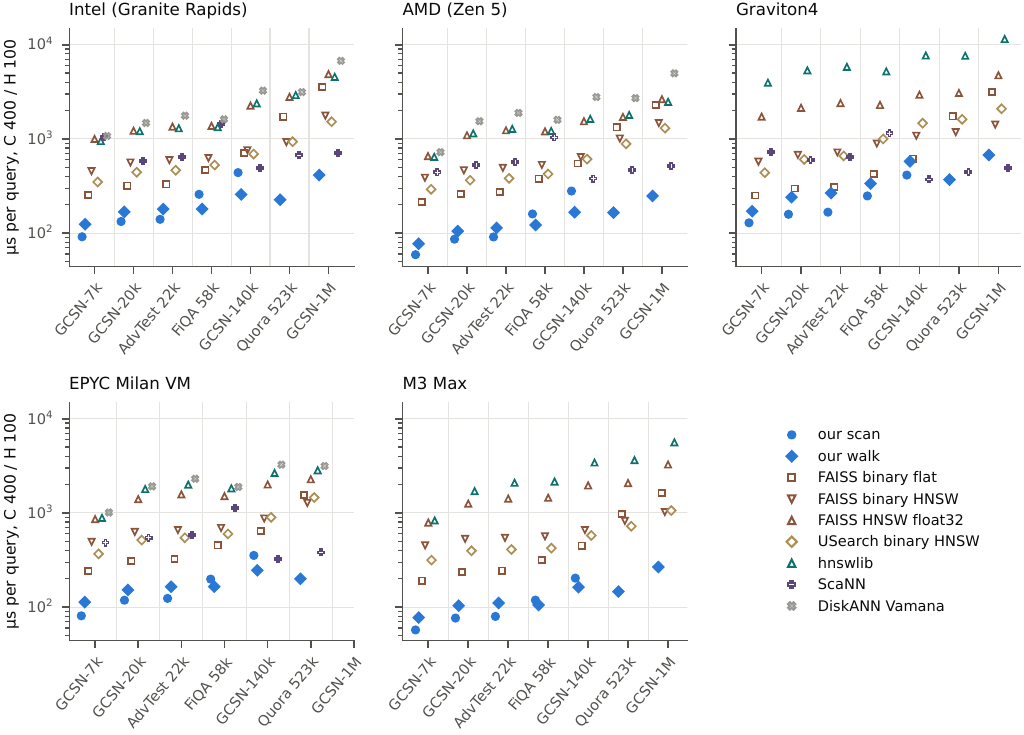}
\caption{\textbf{Our generator is fastest on every set and CPU.} Generator comparison, held-out, per CPU: \us{} per
query of each generator plus the shared int8 screen and rescoring (each in its own implementation), $C = 400$,
$H = 100$, smaller declared effort, one model per set kind. One column per set, ordered by size; the columns are not a
scaling curve. ScaNN and the partition generators keep far less than 99\% of exact quality at this effort
(Tables~\ref{tab:compA-intel}--\ref{tab:compA-mac}); FAISS RaBitQ is in the tables only.}\label{fig:compA}
\end{figure}

\paragraph{One budget, one model per set kind.} Figure~\ref{fig:compA} and Tables~\ref{tab:compA-intel}--\ref{tab:compA-mac}
show the generators at $C = 400$, $H = 100$, each at its smaller declared effort, with CodeRankEmbed on the code sets
and bge-base-en-v1.5 on the BEIR sets. Under the same int8 screen and the same float16 rescoring, retained quality
depends on the generator only through its 400 candidates. In this slice, every graph generator and every flat scan
keeps at least \nm{A400-min-graphflat}\% of exact quality on every set and CPU (lowest values: our walk
\nm{A400-min-ours_walk}\%, our scan \nm{A400-min-ours_scan}\%, FAISS binary HNSW \nm{A400-min-faiss_bin_hnsw}\%, USearch
binary HNSW \nm{A400-min-usearch_b1_rescore}\%). The two partition generators do not at their smaller effort: FAISS
RaBitQ-IVF keeps \nm{A400-lo-faiss_rabitq_ivf}--\nm{A400-hi-faiss_rabitq_ivf}\% and ScaNN
\nm{A400-lo-scann}--\nm{A400-hi-scann}\% of exact quality. Among the generators that keep at least 99\%, one of our two
generators is the fastest in all \nm{A-oursbest} of \nm{A-n} (CPU, set) cells, and the next such generator takes
\nm{A-min} to \nm{A-max}\X as long (geometric mean \nm{A-gm}).

\paragraph{The scalar-rescoring estimate.} Part of this margin is our faster implementation of the shared steps
(Appendix~\ref{app:gengrid}). From the change in time between $H = 50$ and $H = 1000$ at $C = 1000$, where the
candidates are fixed, one rescored vector costs a median \nm{rescore-ours-intel}~\us{} in ours and
\nm{rescore-riv-intel}~\us{} in the shared C++ path on Intel (\nm{rescore-x-intel}\X), \nm{rescore-x-amd}\X{} on AMD
and \nm{rescore-x-arm}\X{} on Graviton4. With the rescoring difference removed by this per-vector estimate, on the
three AWS CPUs, ours is still the fastest in \nm{A-adj-ours} of \nm{A-adj-n} cells, and the next generator takes at
least \nm{A-adj-min}\X as long (geometric mean \nm{A-adj-gm}). The int8 screen difference is not removed, so the
generator margin alone is smaller still. The post-freeze stage clocks measure the shared stages directly: they took a
median \nm{post-shared-ours-intel}~\us{} in our implementation and \nm{post-shared-riv-intel}~\us{} in the libraries'
C++ path on Intel (\nm{post-shared-x-intel}\X), \nm{post-shared-x-amd}\X{} on AMD and \nm{post-shared-x-arm}\X{} on
Graviton4. The estimated gap is real and of that size. The post hoc runs with common SIMD kernels remove it
(Section~\ref{sec:shared}).

\paragraph{Every model, budget and effort.} Over the full grid (\nm{Aall-n} cells of CPU, set, model and budget in
which at least one generator keeps 99\%), whenever one of our generators keeps 99\%, it is the fastest generator that
does (\nm{Aall-exc} exceptions). In \nm{Aall-noours} cells, however, only library generators keep 99\%:
\nm{Aonly-small} of the \nm{Atot-small} cells with $C \le 200$, \nm{Aonly-400} of \nm{Atot-400} at $C = 400$ and
\nm{Aonly-1000} of \nm{Atot-1000} at $C = 1000$. Most of them pair a code set with bge-base-en-v1.5, or FiQA with
CodeRankEmbed. There the 512-bit sign codes rank the true neighbours too low for a small candidate budget, and the
float32 graphs (hnswlib, FAISS HNSW), whose candidates come from full-precision distances, keep 99\% where ours do not.
Across the full grid, the lowest retained quality at $C = 400$, $H = 100$ is \nm{Aall-min-ours_walk}\% for our walk,
\nm{Aall-min-ours_scan}\% for our scan, \nm{Aall-min-faiss_bin_hnsw}\% for FAISS binary HNSW,
\nm{Aall-min-hnswlib_f32}\% for hnswlib and \nm{Aall-min-scann}\% for ScaNN.

\paragraph{Generator speed.} Our exact scan is the faster of our two generators up to 22k vectors on every CPU (the
walk takes \nm{A400-ws-small-min}--\nm{A400-ws-small-max}\X as long). On FiQA and GCSN-140k the walk is faster on the
x86 CPUs and the M3 Max (\nm{A400-ws-mid-min}--\nm{A400-ws-mid-max} of the scan's time) and slower on Graviton4
(\nm{A400-ws-mid-arm-min}--\nm{A400-ws-mid-arm-max}\X); above 150k vectors only the walk runs. The library binary graphs
(FAISS binary HNSW, USearch binary HNSW) take \nm{A400-bw-min}--\nm{A400-bw-max}\X as long as our walk at the same
budget. This compares the generators as built and configured here: graph density, adaptive effort, page policy and
shared-step speed all differ (Appendix~\ref{app:gengrid}). Section~\ref{sec:equal} compares them at equal settings. On
the smallest set, the post-freeze stage clocks show that FAISS binary flat takes \nm{post-fs-min} to
\nm{post-fs-max}\X as long as our scan to generate candidates, for the same exact Hamming scan of the same codes, on
the three AWS CPUs; Section~\ref{sec:counters} measures how much of the gap its default heap selection accounts for.

\paragraph{The int8 screen.} With our walk at $C = 400$, rescoring all 400 candidates ($H = C$; the int8 scores are still
computed and sorted, but no candidate is removed) takes a median \nm{screen-med}\X as long as screening to $H = 100$
(10th--90th percentile \nm{screen-p10}--\nm{screen-p90} over \nm{screen-n} CPU--set--model--effort cells), and retained
quality changes by $\nm{screen-qmin}$ to $\nm{screen-qmax}$. This measures the cost of rescoring 400 instead of 100
vectors, not the cost of the int8 stage itself, which no arm of the main study removes; the post hoc bypass of
Section~\ref{sec:shared} measures it.

\compAtable{intel}{Intel}
\compAtable{amd}{AMD}
\compAtable{arm}{Graviton4}
\compAtable{box}{the EPYC Milan VM}
\compAtable{mac}{the M3 Max}

\noindent The full grid (every budget and both efforts, every set and model) is in \texttt{RESULTS-paper.md} in the
release.

% ------------------------------------------------------------------------------------------------ F
\section{Post-freeze rerun on Quora and GCSN-1M, and the slow rounds}\label{app:post}

\paragraph{Slow rounds in the main study.} Counting a round as slow when its median exceeds 3\X the fastest
round of the same point, \nm{slow-ours} of our \nm{rounds-ours} timed rounds (\nm{slow-ours-pct}\%) are slow, all on
Quora and GCSN-1M, some by a factor of several hundred; none of the \nm{rounds-riv} library rounds is. The slow rounds
cluster on a few machine instances. Every record of the post-freeze runs counts the major page faults of its timed
pass. Our cascade had \nm{post-slow-ours} slow rounds in \nm{post-rounds-ours}, the libraries \nm{post-slow-riv} in
\nm{post-rounds-riv}. Every slow round of ours had at least \nm{post-slow-faults-min} major page faults in its timed
pass (median \nm{post-slow-faults-med}), against a median of \nm{post-fast-faults-med} in our other rounds. In the
generator comparison the stage clocks place the extra time of \nm{post-slowA-rescore} of the \nm{post-slowA-n} slow
rounds in the full-vector rescoring (the float16 vector file) and of the other \nm{post-slowA-int8} in the int8 screen
(the int8 rows); the generator is never the slow stage. Section~\ref{sec:faults} gives the mechanism.

\paragraph{The main-study tail.} The source of the main-study tail (Section~\ref{sec:losses}) is not established. The
JavaScript part of our timed call (the native calls take a median of \nm{postb-native-med}\% of it) and the page cache
are candidates that we did not test.

\paragraph{The pipeline rerun.} On Quora and GCSN-1M we reran our frozen point and the library fastest on dev at
$\fr = 0.99$, with the CPU's $R$ rounds (Table~\ref{tab:postb}). The geometric mean of the ratio over the \nm{postb-n}
cells is \nm{postb-gm} (ours faster by point estimate in \nm{postb-wins}). The native calls of our cascade take
\nm{postb-native-min}--\nm{postb-native-max}\% of its timed query (median \nm{postb-native-med}\%); the rest is
JavaScript orchestration and metadata reads. Our shipped default ($S_1 = 400$) takes
\nm{postb-default-tmin}--\nm{postb-default-tmax}\X the time of our frozen point: more where the frozen point uses a
smaller $S_1$ (below the product floor), less on GCSN-1M with bge, where the frozen point uses $S_1$~=~\nm{csn1m-bge-s1} and
the default retains only \nm{postb-default-qmin} of exact quality, below $\fr = 0.99$.

\begin{table}[t]\centering\scriptsize
\caption{\textbf{The large-set pattern holds in a rerun with page-fault counts.} Post-freeze pipeline comparison,
held-out, $\fr = 0.99$, Quora and GCSN-1M: library / our latency of the rerun (median over rounds, 95\% bootstrap
interval), our slow rounds, the native share of our time, and our shipped default ($S_1 = 400$) as time relative to our
frozen point / retained share.}\label{tab:postb}
\begin{tabular}{llllrrrl}\toprule
CPU & Set & Model & Library & Ratio & Slow & Native & Default\\\midrule
AMD & GCSN-1M & bge & FAISS HNSW-SQ8 & \rr{2.17}{2.09}{2.25} & 0 & 0.92 & 0.35 / 0.9712 \\
AMD & GCSN-1M & jina & FAISS HNSW-SQ8 & \rr{2.47}{2.40}{2.51} & 1 & 0.66 & 1.52 / 0.9989 \\
AMD & Quora & CRE & USearch binary HNSW & \rr{2.79}{0.05}{2.82} & 2 & 0.59 & 2.55 / 0.9996 \\
AMD & Quora & bge & FAISS RaBitQ-HNSW & \rr{1.22}{0.04}{1.25} & 3 & 0.55 & 2.42 / 0.9999 \\
AMD & Quora & jina & FAISS binary HNSW & \rr{3.13}{0.04}{3.23} & 3 & 0.61 & 1.90 / 0.9987 \\
Graviton4 & GCSN-1M & bge & FAISS HNSW float32 & \rr{1.90}{1.89}{1.91} & 0 & 0.92 & 0.35 / 0.9712 \\
Graviton4 & GCSN-1M & jina & USearch binary HNSW & \rr{2.12}{1.56}{2.51} & 0 & 0.74 & 1.62 / 0.9989 \\
Graviton4 & Quora & CRE & FAISS binary HNSW & \rr{1.56}{0.02}{2.06} & 2 & 0.66 & 2.65 / 0.9996 \\
Graviton4 & Quora & bge & FAISS binary HNSW & \rr{\loss{0.74}}{0.01}{0.86} & 1 & 0.62 & 2.28 / 0.9999 \\
Graviton4 & Quora & jina & FAISS binary HNSW & \rr{1.92}{1.55}{2.41} & 0 & 0.67 & 1.84 / 0.9987 \\
Intel & GCSN-1M & bge & FAISS HNSW float32 & \rr{2.23}{1.85}{2.99} & 0 & 0.94 & 0.24 / 0.9712 \\
Intel & GCSN-1M & jina & USearch binary HNSW & \rr{1.32}{0.03}{2.35} & 1 & 0.67 & 1.43 / 0.9989 \\
Intel & Quora & CRE & USearch binary HNSW & \rr{1.70}{1.63}{1.81} & 0 & 0.61 & 2.42 / 0.9996 \\
Intel & Quora & bge & SVS Vamana LeanVec & \rr{\loss{0.59}}{0.58}{0.61} & 0 & 0.59 & 2.24 / 0.9999 \\
Intel & Quora & jina & FAISS binary HNSW & \rr{2.31}{2.17}{2.65} & 0 & 0.63 & 1.76 / 0.9987 \\
 
\bottomrule\end{tabular}
\end{table}

% ------------------------------------------------------------------------------------------------ G
\section{Code ablation}\label{app:codeablation}

Table~\ref{tab:codeablation} gives the post hoc code ablation of Section~\ref{sec:shared} at every budget.

\begin{table}[t]\centering\scriptsize
\caption{\textbf{768-bit codes meet 99\% at smaller budgets in more cells.} Post hoc code ablation, held-out, exact
Hamming scan then float32 rescoring of all $C$ candidates: cells (of \nm{ca-cells} set--model pairs) that meet
$\fr = 0.99$ by the bound, and in brackets the lowest retained share over the cells. Quality only; not
timed.}\label{tab:codeablation}
\begin{tabular}{rllll}\toprule
$C$ & sign, first 512 (ours) & sign, all 768 & rotation, first 512 & rotation, all 768\\\midrule
100 & 9 (0.932) & 16 (0.981) & 10 (0.945) & 15 (0.980) \\
200 & 13 (0.970) & 17 (0.988) & 11 (0.967) & 16 (0.980) \\
400 & 16 (0.982) & 20 (0.996) & 16 (0.982) & 20 (0.994) \\
 
\bottomrule\end{tabular}
\end{table}

% ------------------------------------------------------------------------------------------------ H
\section{Float16 refine, Hamming ties, recall at document level and the self-match check}\label{app:checks}

\paragraph{Float16 refine for the libraries.} The refining dev-fastest libraries of the replication (FAISS HNSW-SQ8 on
AMD, FAISS binary HNSW on Graviton4) ran their frozen points with the float16 rows instead of the float32 originals in
the refine step (\nm{f16-n} cases, held-out, post hoc). Their time changed by a factor of
\nm{f16-tmin}--\nm{f16-tmax} and their retained share by at most \nm{f16-qmax}. In these cases the refine
representation does not account for the pipeline results.

\paragraph{Hamming ties (dev only).} Sign codes produce many equal Hamming distances. On GCSN-7k dev with
CodeRankEmbed, the run of tied candidates crosses the stage-1 cut at $C = 400$ on \nm{ties-cross}\% of queries.
Changing the order inside tie runs changes the retained candidate set on about \nm{ties-set}\% of queries, the top-10
documents on about \nm{ties-top10}\%, and MRR@10 by at most \nm{ties-mrr} over \nm{ties-orders} random tie orders. This analysis
ran on dev before the freeze, with vectors from an earlier embedding run of the same model.

\paragraph{Recall at document level.} On the code sets several vectors map to one document, so vector-level recall
could understate how well the top-10 documents agree. Document-level recall@10 (the top-10 documents against the exact
top-10 documents) gives the same picture as vector-level recall: \nm{recdoc-low} of \nm{recdoc-n} distinct points of
ours fall below 0.9, the lowest at \nm{recdoc-min}. The vector-to-document mapping therefore does not account for the
gap between recall and retrieval quality. A second candidate, that a near neighbour that is not relevant can be replaced
by another without changing MRR@10 or nDCG@10, was not measured. Kuffo et al.~\cite{kuffo2026semantic} find that queries with
few relevant documents among their nearest neighbours are common in embedding sets, which makes this candidate
plausible. The cause of the gap is not established.

\paragraph{The self-match check.}\label{app:selfmatch} The replication plan applies the self-match rule of Quora to any
query id that is also a corpus id. MS MARCO query and passage ids share one number range, so for \nm{sm-n} of the
\nm{rep-msm-nq} queries the rule removed the passage whose id equals the query id, for every system and for exact
search. None of these passages is relevant to its query, but the rule was meant for Quora and has no purpose here. A
post hoc check with the rule off changes no top-10 list of any frozen point (\nm{sm-top10} of the held-out lists), no
exact-search quality, no dev selection or library, and no test result.

% ------------------------------------------------------------------------------------------------ I
\section{Memory and cold start}\label{app:mem}

\paragraph{Method.} Every timed job records the resident set size after loading and after the timed pass (on Linux
from \texttt{/proc}, on macOS from the task's physical footprint as well). A separate \emph{cold} job per frozen point
starts a new process after the page cache is dropped (\texttt{drop\_caches} on Linux, \texttt{purge} on macOS) and
measures index load time and the first query. Memory is resident memory after the timed pass: on Linux \texttt{Rss}
(anonymous and file-backed pages, so memory-mapped index files count when touched). Libraries that refine with the
float32 originals hold them in the harness ($n \times 768 \times 4$ bytes), as their library would. We do not report
memory on the M3 Max: the library harness reads the float32 originals through temporary buffers, and macOS keeps those
freed pages in the process footprint, which inflates the library numbers there. The same read path makes the cold
start of the refining libraries include a buffered copy of the originals, which a production server could avoid by
mapping them; we report cold start as measured and treat it as indicative.

\paragraph{Memory at 1M vectors.} Table~\ref{tab:mem-csn1m} shows memory and cold start at 1M vectors on the Linux
machines (Quora and GCSN-140k in Tables~\ref{tab:mem-quora} and~\ref{tab:mem-dall}). Our cascade holds the graph, the
codes, the int8 rows and the float16 vectors, memory-mapped from its index files, plus the Node.js runtime:
\nm{mem-ours-intel}~GiB on Intel (\nm{mem-ours-amd} on AMD, \nm{mem-ours-arm} on Graviton4), more than
\nm{mem-smaller-intel} of the \nm{mem-nriv-intel} library points on Intel (exact search not counted). Resident memory
also holds harness data (vector keys, id maps, queries and output buffers), different for each harness. The index files
account for about \nm{mem-index-ours}~GiB of our resident memory. The rest (about \nm{mem-unattr-ours}~GiB) is not
attributed; it includes the Node.js runtime and heap. The smallest is USearch int8 at \nm{mem-rivalmin-intel}~GiB; the
libraries that refine with float32 originals use \nm{mem-refine-min-intel}--\nm{mem-refine-max-intel}~GiB, and FAISS
HNSW-SQ8 \nm{mem-rivalmax-intel}~GiB.

\paragraph{Cold start.} Our cold start (load plus first query after the page cache is dropped) is
\nm{cold-ours-intel}~s on Intel against \nm{cold-rivalmin-intel}--\nm{cold-rivalmax-intel}~s for the libraries. The two
measure different work: our index maps its int8 rows and float16 vectors lazily, so most of its reads fall on later
queries, while the libraries read and normalise their float32 originals before the first query. We report the numbers
but draw no conclusion from them.

\memtable{csn1m}{GCSN-1M, CodeRankEmbed}
\memtable{quora}{Quora, bge-base-en-v1.5}
\memtable{dall}{GCSN-140k, CodeRankEmbed}

% ------------------------------------------------------------------------------------------------ J
\section{Tuning budget and build cost}\label{app:extra}

\paragraph{Tuning budget.} The dev selection gave each system its own declared grid (Table~\ref{tab:tuning}): up to
\nm{tune-max} configurations per set and model for the graph families with refine, and \nm{tune-ours} for our cascade.
Our production defaults were tuned earlier on the GCSN-7k dev queries, outside this study.

\paragraph{Build cost.} Table~\ref{tab:build} lists build cost at 1M vectors. Our build took \nm{build-ours-s}~s
(\nm{build-ours-h}~hours) of wall time on one thread with a peak of \nm{build-ours-peak}~GB, the longest wall time of any
build (the longest library build took \nm{build-rival-max-s}~s on \nm{build-threads} threads). In core-seconds,
\nm{build-n-exceed} library families exceed our build at their largest configuration. The peak of
\nm{build-peak-common}~GB shared by most library builds is the harness's input buffer, not the index. Build cost comes from the builds that produced the timed indexes, which ran concurrently under a
memory-admission scheduler, so the wall times are indicative only.

\begin{table}[t]\centering\scriptsize
\caption{\textbf{The dev grids differ in size per family.} Tuning budget: distinct pipeline-comparison configurations
per set and model in the dev sweep (including the widened IVF and ScaNN grids), per AWS CPU. Empty: the system does
not run on that CPU.}\label{tab:tuning}
\begin{tabular}{lrrr}\toprule
System & Intel & AMD & Graviton4\\\midrule
FAISS binary HNSW & 84 & 84 & 84 \\
FAISS HNSW-SQ8 & 84 & 84 & 84 \\
FAISS RaBitQ-HNSW & 84 & 84 & 84 \\
USearch binary HNSW & 84 & 84 & 84 \\
FAISS IVF-PQ fast scan & 42 & 42 & 42 \\
FAISS RaBitQ-IVF & 42 & 42 & 42 \\
DiskANN Vamana & 37 & 37 &  \\
FAISS HNSW float32 & 37 & 37 & 37 \\
hnswlib & 37 & 37 & 37 \\
USearch float16 & 37 & 37 & 37 \\
USearch int8 & 37 & 37 & 37 \\
ScaNN & 22 & 22 & 22 \\
SVS Vamana LeanVec & 12 &  &  \\
SVS Vamana LVQ & 12 &  &  \\
ours & 11 & 11 & 11 \\
FAISS binary flat & 5 & 5 & 5 \\
FAISS RaBitQ flat & 5 & 5 & 5 \\
FAISS exact & 1 & 1 & 1 \\
 
\bottomrule\end{tabular}
\end{table}

\begin{table}[t]\centering\scriptsize
\caption{\textbf{Our single-threaded build takes the longest wall time.} Build cost at 1M vectors (GCSN-1M,
CodeRankEmbed), one row per family: the range over its build grid. Size is the index file only. The refining
libraries also need the float32 originals at serving time (\nm{f32-gb-1m}~GB at 1M), while our \nm{size-ours-gb}~GB
includes our float16 vector file. Builds ran under a memory-admission scheduler, several at a time, so wall times are
indicative. Core-seconds = wall time $\times$ threads (an upper bound for the concurrent library
builds).}\label{tab:build}
\begin{tabular}{lrrrrrr}\toprule
Family & Builds & Wall s & Threads & Core-s & Size GB & Peak RSS GB\\\midrule
FAISS binary flat & 1 & 0 & 16 & 3 & 0.06 & 6.0 \\
FAISS RaBitQ flat & 1 & 4 & 16 & 65 & 0.10 & 6.0 \\
FAISS exact & 1 & 10 & 16 & 165 & 3.09 & 6.0 \\
FAISS RaBitQ-IVF & 2 & 61--205 & 16 & 975--3278 & 0.12 & 6.0 \\
ScaNN & 4 & 80--182 & 16 & 1286--2914 & 3.48--3.88 & 11.7 \\
SVS Vamana LeanVec & 2 & 147--230 & 16 & 2349--3685 & 1.05--1.18 & 7.6 \\
DiskANN Vamana & 6 & 151--1990 & 16 & 2418--31839 & 3.22--3.47 & 6.7 \\
FAISS binary HNSW & 6 & 154--1260 & 16 & 2464--20152 & 0.21--0.59 & 6.0 \\
hnswlib & 6 & 165--4227 & 16 & 2643--67624 & 3.24--3.62 & 6.7 \\
FAISS HNSW float32 & 6 & 182--4882 & 16 & 2917--78120 & 3.23--3.62 & 6.6 \\
USearch binary HNSW & 6 & 205--1235 & 16 & 3283--19755 & 0.21--0.60 & 6.0 \\
FAISS RaBitQ-HNSW & 6 & 221--1464 & 16 & 3539--23419 & 0.25--0.64 & 6.0 \\
FAISS IVF-PQ fast scan & 2 & 350--503 & 16 & 5594--8043 & 0.11--0.12 & 6.0 \\
USearch int8 & 6 & 659--6844 & 16 & 10551--109506 & 0.92--1.31 & 6.0 \\
FAISS HNSW-SQ8 & 6 & 724--5936 & 16 & 11583--94976 & 0.92--1.30 & 6.0 \\
USearch float16 & 6 & 918--4873 & 16 & 14696--77975 & 1.69--2.08 & 6.0 \\
SVS Vamana LVQ & 2 & 924--1468 & 16 & 14785--23481 & 1.30--1.43 & 6.0 \\
ours & 1 & 20303 & 1 & 20303 & 2.77 & 15.7 \\
 
\bottomrule\end{tabular}
\end{table}

% ------------------------------------------------------------------------------------------------ K
\section{Common kernels and the mechanism check per set}\label{app:kernels}

Table~\ref{tab:strong} gives the post hoc generator comparison with common SIMD kernels of Section~\ref{sec:shared},
and Table~\ref{tab:mech} the per-set times of the mechanism check of Section~\ref{sec:counters}. A \texttt{perf
record} profile of FAISS binary HNSW on MS MARCO dev puts \nm{perf-rec-dis-min}--\nm{perf-rec-dis-max}\% of its time in
its per-candidate Hamming distance call, \nm{perf-rec-loop-min}--\nm{perf-rec-loop-max}\% in the search loop and
\nm{perf-rec-heap-min}--\nm{perf-rec-heap-max}\% in its heaps (three AWS CPUs).

\begin{table}[t]\centering\scriptsize
\caption{\textbf{With common SIMD kernels, the libraries' pipelines still take longer.} Post hoc generator comparison,
held-out, $C = 400$, common SIMD kernels in the shared stages: \us{} per query (median over 5 rounds; in brackets
generator + shared stages) with the int8 screen ($H = 100$) and without it (``bypass''), for our walk and the fastest
library generator that keeps 99\% of exact quality. Ratio: library / ours with the screen. Retained: share of exact
nDCG@10, ours ; library.}\label{tab:strong}
\setlength{\tabcolsep}{0.9pt}
\begin{tabular}{llrrlrrrl}\toprule
CPU & Set & Ours & Ours, bypass & Library & Library & Library, bypass & Ratio & Retained\\\midrule
Intel & CQADupStack & 292 (171 + 107) & 431 & USearch binary HNSW & 876 (776 + 91) & 761 & 3.0 & 0.9956 ; 0.9949 \\
Intel & MS MARCO & 305 (186 + 107) & 472 & USearch binary HNSW & 1237 (1134 + 94) & 1351 & 4.1 & 0.9981 ; 0.9957 \\
AMD & CQADupStack & 183 (107 + 69) & 258 & USearch binary HNSW & 783 (683 + 95) & 859 & 4.3 & 0.9956 ; 0.9949 \\
AMD & MS MARCO & 199 (135 + 59) & 283 & USearch binary HNSW & 987 (925 + 57) & 1142 & 5.0 & 0.9981 ; 0.9957 \\
Graviton4 & CQADupStack & 413 (290 + 109) & 531 & FAISS binary HNSW & 1276 (1190 + 81) & 1358 & 3.1 & 0.9956 ; 0.9968 \\
Graviton4 & MS MARCO & 476 (356 + 109) & 598 & FAISS binary HNSW & 1547 (1459 + 81) & 1634 & 3.3 & 0.9981 ; 0.9974 \\
 
\bottomrule\end{tabular}
\end{table}

\begin{table}[t]\centering\scriptsize
\caption{\textbf{Heaps slow our walk; FAISS stays slower with heaps too.} Post hoc mechanism check on the M3 Max,
held-out, $C = 400$, $H = 100$: generator time, \us{} per query (median over 5 rounds). Our walk at $ef = 400$, fixed
(no adaptive rule, early stop or huge pages) or adaptive, with bucket queues or binary heaps; FAISS binary HNSW at
$M = 64$, efC 800, $ef = 400$. Scan: ours, and FAISS binary flat with its default heap or counting top-$k$.}\label{tab:mech}
\setlength{\tabcolsep}{3pt}
\begin{tabular}{l*{8}{r}}\toprule
 & \multicolumn{4}{c}{Our walk} & FAISS & & \multicolumn{2}{c}{FAISS flat}\\
Set & fixed, bucket & fixed, heap & adapt., bucket & adapt., heap & HNSW & Our scan & heap & counting\\\midrule
GCSN-7k & 72 & 95 & 39 & 61 & 309 & 20 & 68 & 26 \\
GCSN-20k & 92 & 119 & 59 & 84 & 384 & 34 & 97 & 49 \\
AdvTest & 95 & 125 & 65 & 93 & 410 & 36 & 103 & 53 \\
FiQA & 108 & 134 & 58 & 84 & 412 & 71 & 162 & 110 \\
GCSN-140k & 163 & 194 & 105 & 136 & 516 & 152 & 273 & 233 \\
Quora & 172 & 194 & 85 & 104 & 740 &  &  &  \\
GCSN-1M & 278 & 307 & 175 & 205 & 1142 &  &  &  \\
 
\bottomrule\end{tabular}
\end{table}

\end{document}